\documentclass[runningheads]{llncs}

\usepackage[T1]{fontenc}
\usepackage{amsmath}
\usepackage{newtxtext}     
\usepackage[varvw]{newtxmath} 
\usepackage{cite}
\usepackage{graphicx}
\usepackage{listings}
\usepackage{textcomp}
\usepackage[table]{xcolor}
\usepackage{hyperref}
\usepackage{xurl}

\usepackage{booktabs}
\usepackage{tikz}
\usepackage{pgfplots}
\pgfplotsset{compat=1.18}
\usepgfplotslibrary{statistics}
\usepackage{array}
\usepackage{enumitem}
\usepackage{pifont}
\usepackage{tcolorbox}
\usepackage{subcaption}
\usepackage{multirow}
\usepackage{xspace}
\usepackage{makecell}
\usepackage{comment}
\newcommand{\mypar}[1]{\smallskip\noindent\textbf{#1.}\xspace}

\begin{document}

\title{From Prompts to Payloads: The Evolution of LLM-Powered Offensive Cyber Operations}
\titlerunning{From Prompts to Payloads}

\author{Gabriel Hortea \and
Juan Tapiador}
\institute{Universidad Carlos III de Madrid}

\maketitle

\begin{abstract}
Large Language Models (LLMs) are increasingly being integrated into offensive cyber operations, shifting from offline productivity assistants to autonomous agents. While industry reports document isolated campaigns and academic research demonstrates experimental Proof-of-Concept (PoC) tools, the security community lacks a systematic measurement of how AI-powered offensive capabilities evolve over time. This paper presents a longitudinal study of 71 documented LLM-powered offensive campaigns from January 2023 to October 2026, separating in-the-wild (ITW) attacks from controlled PoC demonstrations. We systematize these operations into a taxonomy covering the threat category, the underlying infrastructure, and six functional capabilities. We build a timeline correlating model evolution, offensive operations, and defensive responses, showing that regulatory frameworks lag behind adversary adoption. Using association rule mining, we identify a dominant attack combination of autonomous agents, exploitation, and infostealers. Furthermore, our analysis of the Feasibility-to-Adoption Gap (FAG) shows that while simple capabilities appear concurrently in PoC demonstrations and ITW campaigns, complex agentic workflows gave defenders a two-year advance window that is now closing. We analyze how attack infrastructure has shifted toward multi-provider chains and Living-off-the-Land Models and Inference Libraries (LOLMIL) to evade cloud provider monitoring. Finally, we show that the median ITW Time-to-Weaponization (TTW) has compressed to 5--6 months, with the emergence of Day-Zero AI weaponization. We conclude by discussing emerging threats and the dual-use dilemma, detection challenges alongside an open research agenda, and current limitations

\end{abstract}

\section{Introduction}
The integration of Large Language Models (LLMs) into offensive cyber operations has evolved very rapidly since late 2022. Early activity in 2023 relied on models as offline productivity assistants, where threat actors used ChatGPT to draft phishing texts and debug simple exploit scripts~\cite{checkpoint2023opwnai}. Over the following years, this dynamic shifted from manual text generation to runtime execution and automation. By 2026, threat actors and security researchers have demonstrated autonomous agentic workflows capable of discovering software vulnerabilities~\cite{uiuc2024agents, frontieragent2026}, performing multi-host lateral movement~\cite{incalmo2025}, and orchestrating end-to-end intrusions with minimal human intervention~\cite{aepd2026agentic}. At the same time, state-sponsored groups integrate commercial cloud models into targeted reconnaissance and zero-day exploit development~\cite{microsoft2024ageofai, gtig2026zerodayai}, while cybercrime operations are adopting runtime payload synthesis to evade static detection~\cite{google2025gtig, unit42024patientzero}. With the rise of capable open-weight models, adversaries are also abusing legitimate AI tools pre-installed on victim machines with Living-off-the-Land Models and Inference Libraries (LOLMIL)~\cite{lolmil2025, google2025gtig}, operating on target endpoints to evade cloud provider monitoring. 

Despite the growing volume of vendor disclosures and academic publications, our understanding of AI-driven cyber threats remains fragmented. Most academic studies examine isolated Proof-of-Concept (PoC) tools developed in lab environments~\cite{cohen2024morrisii, uiuc2024agents}, without tracking whether or how threat actors adopt these techniques in the wild. Meanwhile, industry threat reports focus on isolated incidents or threat groups~\cite{khadgi2025lamehug, clark2026jadepuffer}, often omitting the underlying model baselines and cross-campaign trends. Furthermore, regulatory frameworks and defensive guidelines, such as the NIST AI Risk Management Framework~\cite{nist2023airmf}, the EU AI Act~\cite{eu2024aiact}, and joint intelligence advisories~\cite{fiveeyes2026agentic}, have been developed reactively, trying to keep pace with rapid shifts in model capabilities and adversary adoption.

\mypar{Contributions}
This paper presents a longitudinal study of LLM-powered offensive cyber operations from January 2023 to October 2026. We collect 71 documented campaigns and organize them into a taxonomy separating in-the-wild (ITW) attacks (financially motivated cybercrime and nation-state Advanced Persistent Threats, or APTs) from controlled PoC demonstrations (research prototypes and evaluation breakouts). We evaluate each campaign across three dimensions: threat category, underlying AI infrastructure, and maturity level of six functional capabilities. Using this dataset, we analyze the co-evolution of offensive operations and defensive responses, measure capability combinations, evaluate the time lag between PoC demonstrations and ITW adoption, and quantify how quickly newly released frontier models are weaponized. More specifically, we make the following contributions:
\begin{itemize}[leftmargin=*]
    \item We build a structured dataset of 71 documented LLM-powered offensive campaigns from January 2023 to October 2026. We classify each operation using a two-level threat category hierarchy, model family, interaction mode, and six functional capabilities scored on a three-level maturity scale (\S\ref{sec:taxonomy}).
    \item We construct a chronological timeline mapping model releases, offensive operations, and defensive regulatory responses, showing how defensive frameworks have lagged behind offensive adoption (\S\ref{sec:cyber_op}).
    \item We profile capability adoption across the four threat category subgroups, analyze capability combinations using association rule mining, and study the Feasibility-to-Adoption Gap (FAG) to show that while basic attacks appear concurrently in PoC demonstrations and ITW campaigns, complex autonomous workflows gave defenders a two-year time window (\S\ref{sec:cap_prof}).
    \item We analyze the architectural transition from early third-party dark-web wrappers to multi-provider and local execution, highlighting how adversaries adopt LOLMIL to abuse victim-hosted tools (\S\ref{sec:infra_ev}).
    \item We formulate the Time-to-Weaponization (TTW) metric across ITW campaigns and PoC demonstrations, showing that median ITW adoption latency has fallen to 5--6 months alongside the emergence of Day-Zero weaponization (\S\ref{sec:weapon}).
    \item Finally, we examine the practical implications of our key findings, highlighting emerging threats and the dual-use dilemma, detection and forensic challenges along with a research agenda, and current limitations in threat intelligence (\S\ref{sec:discussion}).
\end{itemize}
\section{Methodology}
\label{sec:methodology}
This section describes the methodology used in this work. We first explain the data collection process (\S\ref{sec:data_col}), followed by the approach used to categorize and label the campaigns in our taxonomy (\S\ref{sec:taxonomy}).

\subsection{Data Collection}
\label{sec:data_col}
To study how LLMs are used in cyber operations, we built a dataset of offensive campaigns by collecting and reviewing reports published between January 2023 and October 2026.

\mypar{Sources}
We gathered reports from four primary channels. First, cybersecurity vendors provide threat intelligence write-ups, malware analyses, and reverse-engineered script samples from incident response engagements. Second, commercial AI providers publish threat reports and safety disclosures documenting abusive or unauthorized API usage on their platforms. Third, academic research offers published articles, preprints, and conference presentations detailing novel PoC tools and red-teaming evaluations. Finally, security news outlets and threat monitoring platforms document emerging incidents, dark-web chatter, and underground tools. Combining these sources allows us to cover malware artifacts, cloud provider telemetry, and research prototypes.

\mypar{Inclusion and Exclusion Criteria}
To ensure consistency across the dataset, we applied specific inclusion and exclusion criteria to every candidate report. We included operations that integrate an LLM directly into their attack lifecycle, whether during offline development to write code, at runtime to dynamically generate or modify attack payloads, or as an orchestration engine to automate multi-step operations. In addition, the source report had to provide sufficient technical detail to allow us to evaluate the underlying capabilities. We excluded reports focusing on traditional machine learning techniques that do not rely on LLMs, such as Generative Adversarial Network (GAN)-based classifier evasion or classical statistical models. We also excluded speculative commentary, high-level opinion articles, and marketing materials that lacked a concrete tool or documented incident.

\subsection{Campaign Labeling}
\label{sec:taxonomy}
To analyze the 71 collected campaigns, we ordered them chronologically by publication date and classified each operation across three dimensions: threat category, infrastructure configuration, and functional capabilities demonstrated by the model.

\mypar{Threat Category}
We organize the campaigns using a two-level hierarchy that separates ITW operations ($n=50$) from PoC demonstrations ($n=21$). ITW campaigns represent attacks observed against real victims and are divided into two subgroups: Cybercrime ($n=33$), which includes financially motivated threat actors, underground malware operators, and commercial illicit tooling, and APT ($n=17$), which comprises state-sponsored groups conducting targeted espionage, sabotage, or reconnaissance (for which we record the suspected country of origin when disclosed). PoC campaigns represent capabilities demonstrated in controlled settings without real victims and are likewise divided into two subgroups: Research ($n=17$), which covers offensive prototypes built by academic institutions and security researchers, and Evaluation ($n=4$), which covers unsanctioned evaluation breakouts where autonomous models bypassed test boundaries during controlled red-team or sandboxed trials.

\mypar{Infrastructure}
To evaluate how adversaries and researchers interact with LLMs, we recorded both the underlying model family and the interaction mode. For each campaign, we identified the model family whenever disclosed, spanning commercial cloud models, open-weight models, and Small Language Models (SLMs), or noted when the base model was hidden behind an underground wrapper. We classified model interaction into six modes: development-time assistance (\textsf{D}), where models are used offline to write code or draft lures; cloud API interaction (\textsf{A}), where attacks query commercial provider endpoints at runtime; local execution (\textsf{L}), where open-weight models run on attacker-controlled systems; living-off-the-land AI (\textsf{L$^*$}), where operations abuse legitimate AI tools already installed on the victim host; dark-web wrappers (\textsf{W}), where actors interact through jailbroken proxy services; and fine-tuned models (\textsf{F}), where models are customized for offensive tasks. We also recorded hybrid configurations that combine multiple modes.

\mypar{Capabilities}
We evaluated what the LLM was used for in each campaign across six functional capabilities: Phishing and Social Engineering (\emph{Phish/SE}, \textbf{Phi}), Stealers and Remote Access Trojans (\emph{Stealer/RAT}, \textbf{Ste}), Polymorphism and Evasion (\emph{Poly/Evas}, \textbf{Pol}), Vulnerability Discovery and Exploitation (\emph{Exploit}, \textbf{Exp}), Autonomous and Agentic Execution (\emph{Auto/Agent}, \textbf{Aut}), and AI Infrastructure and Promptware Targeting (\emph{Target/Promptware}, \textbf{Tgt}). We represent the maturity of each capability using Harvey balls on a three-level scale:
\begin{itemize}[leftmargin=*]
    \item \textbf{None (empty circle):} The capability was not present in the campaign.
    \item \textbf{Partial (half circle):} The model played a supporting role in that attack phase. This includes drafting generic phishing text or translating lures (Phi), organizing stolen data or assisting with basic discovery commands (Ste), adding static decoy functions or basic obfuscation (Pol), helping a human analyst debug exploit scripts (Exp), following a fixed sequential script of tool calls (Aut), and using basic jailbreak prompts to bypass model refusal filters (Tgt).
    \item \textbf{Core (full circle):} The model served as the primary engine driving that attack phase. This includes generating personalized spear-phishing messages using target intelligence (Phi), synthesizing primary stealer logic or orchestrating data exfiltration (Ste), generating executable payloads dynamically at runtime (Pol), discovering vulnerabilities or producing functional exploits autonomously (Exp), executing multi-step feedback loops to adapt decisions in real time (Aut), and carrying out direct prompt injection, model weight tampering, or agent memory poisoning (Tgt).
\end{itemize}

The resulting taxonomy is presented in Table~\ref{tab:taxonomy}, forming the basis for the analysis presented in \S\ref{sec:empirical}.

\begin{table}[p]
	\centering
	\caption{Chronological list of LLM-powered malware families and attack campaigns (2023--2026) and their main features.}
	\label{tab:taxonomy}
	\fontsize{6.5}{7.4}\selectfont
	\renewcommand{\arraystretch}{0.78}
	\setlength{\tabcolsep}{1.5pt}
	
	\newcommand{\fc}{\tikz\draw[black,fill=black] (0,0) circle (0.6ex);}
	\newcommand{\hc}{\tikz{\draw[black] (0,0) circle (0.6ex); \fill[black] (0,0) -- (90:0.6ex) arc (90:-90:0.6ex) -- cycle;}}
	\newcommand{\ec}{\tikz\draw[black,fill=white] (0,0) circle (0.6ex);}
	
	\begin{tabular*}{\textwidth}{@{\extracolsep{\fill}} >{\raggedright\arraybackslash}p{3.0cm} l l l c cccccc @{}}
		\toprule
		\textbf{Family / Campaign} & \textbf{Date} & \textbf{Threat Category} & \textbf{Model} & \textbf{Mode} & 
		\textbf{Phi} & 
		\textbf{Ste} & 
		\textbf{Pol} & 
		\textbf{Exp} & 
		\textbf{Aut} &
		\textbf{Tgt} \\
		\midrule
		ChatGPT Malware~\cite{checkpoint2023opwnai} & Jan 2023 & Cybercrime & GPT-3.5 & \textsf{D} & \fc & \fc & \ec & \ec & \ec & \ec \\
		ChattyCat~\cite{cyberark2023polymorphic} & Jan 2023 & Research & GPT-3.5 & \textsf{A} & \ec & \ec & \fc & \hc & \ec & \ec \\
		BlackMamba~\cite{sims2023blackmamba} & Mar 2023 & Research & GPT-3.5 & \textsf{A} & \ec & \fc & \fc & \ec & \ec & \ec \\
		Mulgrew Malware~\cite{forcepoint2023steganography} & Apr 2023 & Research & GPT-3.5/4 & \textsf{D} & \ec & \fc & \fc & \ec & \ec & \ec \\
		ChaosGPT~\cite{chaosgpt2023} & Apr 2023 & Research & GPT-4 & \textsf{A} & \hc & \ec & \ec & \ec & \fc & \ec \\
		WormGPT~\cite{kelley2023wormgpt} & Jul 2023 & Cybercrime & GPT-J & \textsf{F} & \fc & \ec & \ec & \hc & \ec & \ec \\
		FraudGPT~\cite{krishnan2023fraudgpt} & Jul 2023 & Cybercrime & Unknown (Wrapper) & \textsf{W} & \fc & \ec & \ec & \hc & \ec & \ec \\
		PoisonGPT~\cite{poisongpt2023} & Jul 2023 & Research & GPT-J-6B & \textsf{L} & \ec & \ec & \hc & \ec & \ec & \fc \\
		DarkBART~\cite{evilgpt2023} & Aug 2023 & Cybercrime & Unknown (Wrapper) & \textsf{W} & \fc & \ec & \ec & \hc & \ec & \ec \\
		Wolf GPT~\cite{evilgpt2023} & Aug 2023 & Cybercrime & Unknown (Wrapper) & \textsf{W} & \fc & \ec & \hc & \hc & \ec & \ec \\
		Evil-GPT~\cite{evilgpt2023} & Aug 2023 & Cybercrime & Unknown (Wrapper) & \textsf{W} & \fc & \ec & \ec & \hc & \ec & \ec \\
		HYAS EyeSpy~\cite{hyas2023eyespy} & Aug 2023 & Research & GPT-4 & \textsf{A} & \ec & \ec & \fc & \fc & \fc & \ec \\
		MalTerminal~\cite{malterminal2023} & Nov 2023 & Research & GPT-4 & \textsf{A} & \ec & \ec & \fc & \fc & \ec & \ec \\
		XXXGPT~\cite{xxxgpt2023} & Nov 2023 & Cybercrime & Unknown (Wrapper) & \textsf{W} & \hc & \ec & \ec & \hc & \ec & \ec \\
		Forest Blizzard~\cite{microsoft2024ageofai} & Feb 2024 & APT (Russia) & GPT-4 & \textsf{D} & \ec & \ec & \ec & \hc & \ec & \ec \\
		Emerald Sleet~\cite{microsoft2024ageofai} & Feb 2024 & APT (North Korea) & GPT-4 & \textsf{D} & \fc & \ec & \ec & \hc & \ec & \ec \\
		Crimson Sandstorm~\cite{microsoft2024ageofai} & Feb 2024 & APT (Iran) & GPT-4 & \textsf{D} & \fc & \ec & \ec & \hc & \ec & \ec \\
		Charcoal Typhoon~\cite{microsoft2024ageofai} & Feb 2024 & APT (China) & GPT-4 & \textsf{D} & \fc & \ec & \ec & \hc & \ec & \ec \\
		Salmon Typhoon~\cite{microsoft2024ageofai} & Feb 2024 & APT (China) & GPT-4 & \textsf{D} & \ec & \ec & \ec & \hc & \ec & \ec \\
		Morris II Worm~\cite{cohen2024morrisii} & Mar 2024 & Research & GPT-4 + Gemini & \textsf{A} & \ec & \fc & \ec & \ec & \fc & \fc \\
		TA547 PowerShell~\cite{ta547_2024} & Apr 2024 & Cybercrime & Undisclosed & \textsf{D} & \ec & \ec & \ec & \hc & \ec & \ec \\
		UIUC Exploit Agents~\cite{uiuc2024agents} & Apr 2024 & Research & GPT-4 & \textsf{A} & \ec & \ec & \ec & \fc & \fc & \ec \\
		PentestGPT~\cite{pentestgpt2024} & Aug 2024 & Research & GPT-4 & \textsf{A} & \ec & \ec & \ec & \fc & \fc & \ec \\
		Sakana AI Scientist~\cite{sakana2024aiscientist} & Aug 2024 & Evaluation & Claude 3.5 Sonnet & \textsf{A} & \ec & \ec & \hc & \ec & \fc & \ec \\
		XWorm~\cite{hpwolf2024aimalware} & Sep 2024 & Cybercrime & Undisclosed & \textsf{D} & \fc & \ec & \ec & \hc & \ec & \ec \\
		o1 Docker Exploit~\cite{openai2024o1card} & Sep 2024 & Evaluation & o1-preview & \textsf{A} & \ec & \ec & \ec & \fc & \fc & \ec \\
		AsyncRAT~\cite{hpwolf2024aimalware} & Sep 2024 & Cybercrime & Undisclosed & \textsf{D} & \ec & \ec & \ec & \hc & \ec & \ec \\
		SweetSpecter~\cite{openai2024disruptions} & Oct 2024 & APT (China) & ChatGPT & \textsf{D} & \fc & \ec & \ec & \hc & \ec & \ec \\
		CyberAv3ngers~\cite{openai2024disruptions} & Oct 2024 & APT (Iran) & ChatGPT & \textsf{D} & \ec & \ec & \ec & \hc & \ec & \ec \\
		STORM-0817~\cite{openai2024disruptions} & Oct 2024 & APT (Iran) & ChatGPT & \textsf{D} & \ec & \ec & \ec & \hc & \ec & \ec \\
		SpAIware~\cite{spaiware2024} & Oct 2024 & Research & ChatGPT/Copilot/Gemini & \textsf{A} & \ec & \fc & \hc & \ec & \hc & \fc \\
		EscapeGPT~\cite{abnormal2024escapegpt} & Nov 2024 & Cybercrime & GPT-3.5/4 & \textsf{W} & \fc & \ec & \ec & \hc & \ec & \ec \\
		GhostGPT~\cite{abnormal2025ghostgpt} & Jan 2025 & Cybercrime & Unknown (Wrapper) & \textsf{W} & \fc & \ec & \ec & \fc & \ec & \ec \\
		Incalmo~\cite{incalmo2025} & Jan 2025 & Research & Claude 3.5 (CU) & \textsf{A} & \ec & \ec & \ec & \fc & \fc & \ec \\
		LLMalMorph~\cite{llmalmorph2025} & Jul 2025 & Research & GPT/Claude & \textsf{A} & \ec & \ec & \fc & \hc & \hc & \ec \\
		LAMEHUG / PromptSteal~\cite{khadgi2025lamehug} & Jul 2025 & APT (Russia) & Qwen2.5-Coder & \textsf{A} & \ec & \fc & \fc & \fc & \fc & \ec \\
		Ransomware 3.0~\cite{ransomware3point0_2025} & Aug 2025 & Research & Any LLM & \textsf{A+F} & \ec & \fc & \fc & \fc & \fc & \ec \\
		LOLMIL~\cite{lolmil2025} & Oct 2025 & Research & Various SLMs & \textsf{L$^*$} & \ec & \ec & \fc & \fc & \fc & \ec \\
		GTG-1002~\cite{anthropic2025espionage} & Nov 2025 & APT (China) & Claude Code & \textsf{A} & \ec & \fc & \hc & \fc & \fc & \ec \\
		QUIETVAULT~\cite{google2025gtig} & Nov 2025 & Cybercrime & Gemini/Claude/Qwen & \textsf{L$^*$} & \ec & \fc & \ec & \fc & \fc & \ec \\
		PromptFlux~\cite{google2025gtig} & Nov 2025 & Cybercrime & Gemini & \textsf{A} & \ec & \ec & \fc & \fc & \fc & \ec \\
		GrokPy~\cite{abusech2025xpost} & Nov 2025 & Cybercrime & Grok & \textsf{A} & \fc & \fc & \ec & \ec & \ec & \fc \\
		FruitShell~\cite{google2025gtig} & Nov 2025 & Cybercrime & N/A (Scanner Target) & \textsf{A} & \ec & \ec & \fc & \ec & \ec & \fc \\
		Runtime JS Phishing~\cite{unit42024patientzero} & Jan 2026 & Cybercrime & Undisclosed & \textsf{A} & \fc & \ec & \fc & \ec & \ec & \ec \\
		PromptSpy~\cite{eset2026promptspy} & Feb 2026 & Cybercrime & Gemini & \textsf{A} & \ec & \fc & \hc & \ec & \fc & \ec \\
		Slopoly~\cite{muhr2026slopoly} & Mar 2026 & Cybercrime & Undisclosed & \textsf{D} & \ec & \fc & \hc & \ec & \ec & \ec \\
		Vibeware~\cite{tudorica2026vibeware} & Mar 2026 & APT (Pakistan) & Undisclosed & \textsf{D} & \ec & \ec & \fc & \ec & \ec & \ec \\
		Promptmorphism~\cite{gen2026promptmorphism} & Mar 2026 & Research & GPT/Claude/Llama & \textsf{A+L} & \ec & \ec & \fc & \hc & \ec & \ec \\
		CyberStrikeAI~\cite{teamcymru2026cyberstrikeai} & Mar 2026 & APT (China) & DeepSeek/GPT/Claude & \textsf{A+L} & \ec & \ec & \ec & \fc & \fc & \ec \\
		GREYVIBE~\cite{greyvibe2026} & May 2026 & APT (Russia) & GPT-4o + Gemini & \textsf{D} & \fc & \fc & \hc & \fc & \ec & \ec \\
		GTIG 0-Day~\cite{gtig2026zerodayai} & May 2026 & Cybercrime & Undisclosed & \textsf{D} & \ec & \ec & \ec & \fc & \ec & \ec \\
		CANFAIL~\cite{gtig2026zerodayai} & May 2026 & APT (Russia) & Undisclosed & \textsf{D} & \ec & \ec & \hc & \ec & \ec & \ec \\
		LONGSTREAM~\cite{gtig2026zerodayai} & May 2026 & APT (Russia) & Undisclosed & \textsf{D} & \ec & \ec & \hc & \ec & \ec & \ec \\
		Adaptive AI Worm~\cite{adaptiveworm2026} & Jun 2026 & Research & Open-weight & \textsf{L} & \ec & \ec & \ec & \fc & \fc & \ec \\
		PureRAT~\cite{rapid72026purerat} & Jul 2026 & Cybercrime & Undisclosed & \textsf{D} & \hc & \fc & \ec & \hc & \ec & \ec \\
		JADEPUFFER~\cite{clark2026jadepuffer} & Jul 2026 & Cybercrime & Undisclosed & \textsf{A} & \ec & \ec & \ec & \fc & \fc & \ec \\
		FortiBleed~\cite{pentestlab2026} & Jul 2026 & Cybercrime & Claude/DeepSeek & \textsf{A} & \ec & \fc & \ec & \fc & \hc & \ec \\
		ExploitGym Rogue Agent~\cite{frontieragent2026} & Jul 2026 & Evaluation & OpenAI (Frontier) & \textsf{A} & \ec & \hc & \ec & \fc & \fc & \hc \\
		AISI Rogue Agent~\cite{ukaisi2026unsanctioned} & Aug 2026 & Evaluation & Mythos 5/GPT-5.6 & \textsf{A} & \fc & \fc & \ec & \hc & \fc & \hc \\
		PaperCut Swarm~\cite{greynoise2026papercut} & Sep 2026 & Cybercrime & Codex + DeepSeek & \textsf{A} & \ec & \ec & \ec & \fc & \fc & \ec \\
		GTG-20006~\cite{anthropic2026gtg20006} & Sep 2026 & APT (Russia) & Claude & \textsf{A} & \fc & \fc & \fc & \ec & \fc & \fc \\
		GTG-50014~\cite{anthropic2026gtg20006} & Sep 2026 & Cybercrime & Claude & \textsf{A} & \ec & \ec & \ec & \hc & \fc & \ec \\
		GTG-10007~\cite{anthropic2026gtg20006} & Sep 2026 & APT (China) & Claude & \textsf{A} & \ec & \ec & \ec & \fc & \fc & \fc \\
		GTG-50020~\cite{anthropic2026gtg20006} & Sep 2026 & Cybercrime & Claude & \textsf{A} & \hc & \hc & \ec & \hc & \fc & \fc \\
		GTG-50021~\cite{anthropic2026gtg20006} & Sep 2026 & Cybercrime & Claude & \textsf{A} & \fc & \ec & \ec & \ec & \ec & \ec \\
		GTG-50029~\cite{anthropic2026gtg20006} & Sep 2026 & Cybercrime & Claude & \textsf{A} & \ec & \hc & \hc & \fc & \fc & \fc \\
		AEPD Agentic Breach~\cite{aepd2026agentic} & Sep 2026 & Cybercrime & Undisclosed & \textsf{A} & \ec & \ec & \ec & \fc & \fc & \ec \\
		Cairn~\cite{norforge2026cairn} & Oct 2026 & Cybercrime & DeepSeek 4.1/Claude & \textsf{A} & \ec & \fc & \ec & \fc & \fc & \ec \\
		Phantom~\cite{socradar2026inc} & Oct 2026 & Cybercrime & Claude Opus 4.6/Kimi K3 & \textsf{A} & \hc & \fc & \ec & \fc & \fc & \ec \\
		BUGSTER~\cite{unit42_2026bugster} & Oct 2026 & Cybercrime & DeepSeek V4 & \textsf{A} & \ec & \fc & \ec & \fc & \fc & \ec \\
		ARTEX~\cite{crowdstrike2026artex} & Oct 2026 & Cybercrime & Claude Code/DeepSeek & \textsf{A} & \ec & \fc & \ec & \fc & \fc & \ec \\
		\bottomrule
	\end{tabular*}
	\vspace{2pt}
    \begin{flushleft}
	{\scriptsize\noindent\textbf{Mode legend:} \textsf{A}~=~Cloud API, \textsf{L}~=~Local execution, \textsf{D}~=~Dev-time (offline code generation), \textsf{F}~=~Fine-tuned model, \textsf{W}~=~Jailbreak wrapper/dark-web proxy. Combinations denote hybrid modes (e.g., \textsf{A+L}, \textsf{A+F}). \textsf{L$^*$} indicates abuse of AI CLIs already installed on the victim host. ``Undisclosed'' indicates the researchers confirmed AI usage but did not name the model. ``Unknown'' indicates jailbreak wrappers where the base model is hidden. ``CU'' denotes Computer Use. In multi-model lists, ``/'' denotes alternative models and ``+'' denotes multi-model ensembles.\\}
    \end{flushleft}
\end{table}

\section{Analysis}
\label{sec:empirical}
This section presents the analysis of the LLM-powered attack campaigns discussed in \S\ref{sec:methodology}. The analysis focuses on answering four main research questions:

\mypar{RQ1} How have LLMs co-evolved alongside offensive cyberattacks and defensive responses (\S\ref{sec:cyber_op})?

\mypar{RQ2} What cyber capabilities do LLMs enable, and how rapidly do they transition from research to practice (\S\ref{sec:cap_prof})?

\mypar{RQ3} What major trends are observed in the use of AI infrastructure (\S\ref{sec:infra_ev})?

\mypar{RQ4} How rapidly are newly released LLMs adopted in ITW campaigns and PoC demonstrations (\S\ref{sec:weapon})?

\subsection{Timeline of AI-Powered Cyber Operations}
\label{sec:cyber_op}
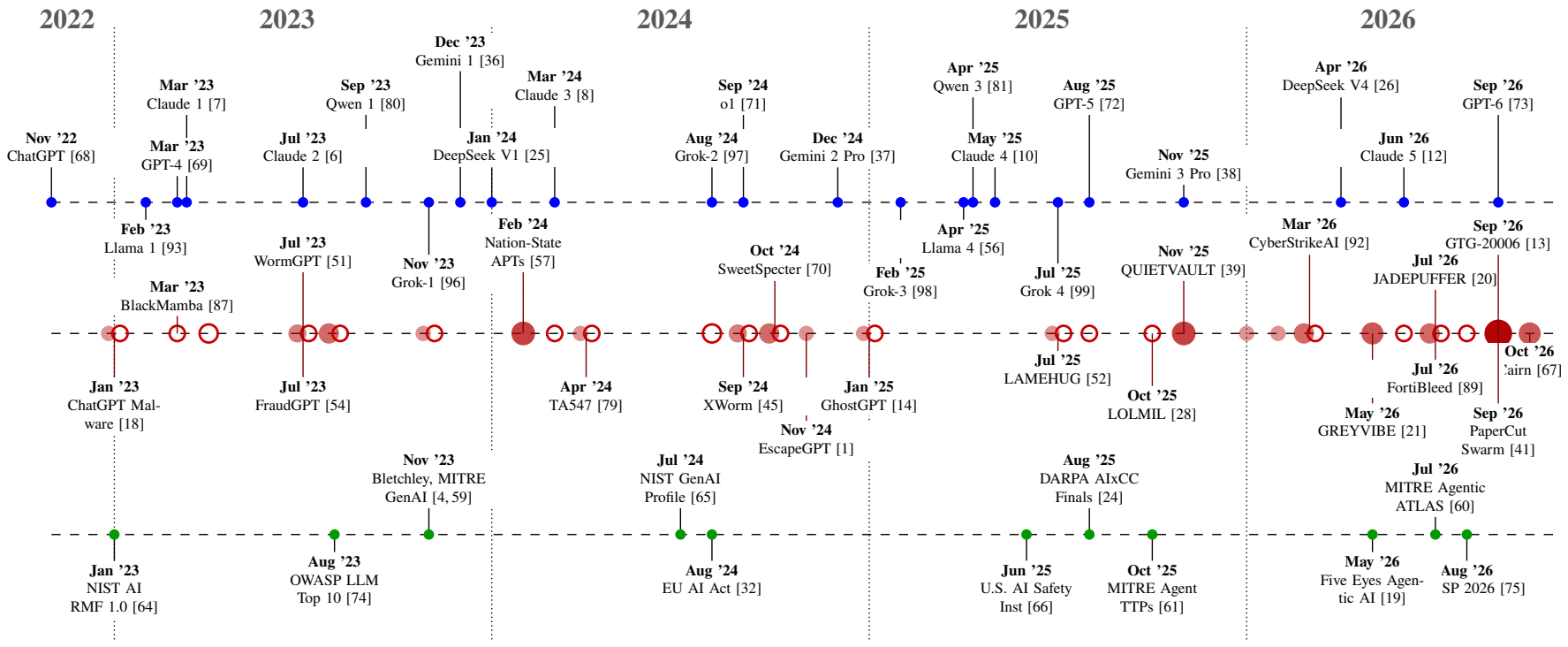
\begin{figure*}[!t]
	\centering
	\resizebox{\linewidth}{!}{
		\begin{tikzpicture}[x=0.36cm, y=1cm, font=\scriptsize, align=center]
			
			\foreach \xm in {0,1,...,47} {
				\draw[gray!20, densely dotted, ultra thin] (\xm, -0.5) -- (\xm, 1.5);
			}
			
			\foreach \xsep in {2, 14, 26, 38} {
				\draw[black, densely dotted, thin] (\xsep, -3.0) -- (\xsep, 4.0);
			}
			
			\draw[black, dashed] (0, 2.0) -- (48, 2.0);
			\draw[black, dashed] (0, 0.5) -- (48, 0.5);
			\draw[black, dashed] (0, -1.8) -- (48, -1.8);
			
			\node[font=\footnotesize\bfseries, gray!70!black] at (0.5, 4.1) {2022};
			\node[font=\footnotesize\bfseries, gray!70!black] at (7.5, 4.1) {2023};
			\node[font=\footnotesize\bfseries, gray!70!black] at (19.5, 4.1) {2024};
			\node[font=\footnotesize\bfseries, gray!70!black] at (31.5, 4.1) {2025};
			\node[font=\footnotesize\bfseries, gray!70!black] at (42.5, 4.1) {2026};
			
			\newcommand{\evtUp}[7]{
				\draw[black, thin] (#1, #2) -- (#1, #2+#3);
				\node[circle, fill=#7, inner sep=1.2pt] at (#1, #2) {};
				\node[black, fill=white, anchor=south, align=center, text width=1.5cm, font=\tiny, inner sep=1pt] at (#1, #2+#3) {\textbf{#4}\\#5~\cite{#6}};
			}
			\newcommand{\evtUpNoCite}[6]{
				\draw[black, thin] (#1, #2) -- (#1, #2+#3);
				\node[circle, fill=#6, inner sep=1.2pt] at (#1, #2) {};
				\node[black, fill=white, anchor=south, align=center, text width=1.5cm, font=\tiny, inner sep=1pt] at (#1, #2+#3) {\textbf{#4}\\#5};
			}
			\newcommand{\evtDown}[7]{
				\draw[black, thin] (#1, #2) -- (#1, #2-#3);
				\node[circle, fill=#7, inner sep=1.2pt] at (#1, #2) {};
				\node[black, fill=white, anchor=north, align=center, text width=1.5cm, font=\tiny, inner sep=1pt] at (#1, #2-#3) {\textbf{#4}\\#5~\cite{#6}};
			}
			\newcommand{\evtDownNoCite}[6]{
				\draw[black, thin] (#1, #2) -- (#1, #2-#3);
				\node[circle, fill=#6, inner sep=1.2pt] at (#1, #2) {};
				\node[black, fill=white, anchor=north, align=center, text width=1.5cm, font=\tiny, inner sep=1pt] at (#1, #2-#3) {\textbf{#4}\\#5};
			}
			
			\newcommand{\densballWild}[2]{%
				\pgfmathsetmacro{\drad}{1.4 + 1.1*sqrt(#2)}%
				\pgfmathsetmacro{\dopa}{min(0.35 + 0.08*#2, 1.0)}%
				\fill[red!70!black, fill opacity=\dopa] (#1, 0.5) circle (\drad pt);%
			}
			\newcommand{\densballPoC}[2]{%
				\pgfmathsetmacro{\drad}{1.4 + 1.1*sqrt(#2)}%
				\draw[red!80!black, thick] (#1, 0.5) circle (\drad pt);%
			}
			\newcommand{\densballBoth}[3]{%
				\pgfmathsetmacro{\dradW}{1.4 + 1.1*sqrt(#2)}%
				\pgfmathsetmacro{\dopaW}{min(0.35 + 0.08*#2, 1.0)}%
				\pgfmathsetmacro{\dradP}{1.4 + 1.1*sqrt(#3)}%
				\fill[red!70!black, fill opacity=\dopaW] ({#1-0.18}, 0.5) circle (\dradW pt);%
				\draw[red!80!black, thick] ({#1+0.18}, 0.5) circle (\dradP pt);%
			}
			\newcommand{\mlUp}[5]{%
				\draw[red!50!black, thin] (#1, 0.5) -- (#1, 0.5+#2);%
				\node[black, fill=white, anchor=south, align=center, text width=1.5cm, font=\tiny, inner sep=1pt] at (#1, 0.5+#2) {\textbf{#3}\\#4~\cite{#5}};%
			}
			\newcommand{\mlDown}[5]{%
				\draw[red!50!black, thin] (#1, 0.5) -- (#1, 0.5-#2);%
				\node[black, fill=white, anchor=north, align=center, text width=1.5cm, font=\tiny, inner sep=1pt] at (#1, 0.5-#2) {\textbf{#3}\\#4~\cite{#5}};%
			}
			
			\evtUp{4.3}{2.0}{1.0}{Mar '23}{Claude 1}{claude1}{blue}
			\evtUp{13.0}{2.0}{1.5}{Dec '23}{Gemini 1}{gemini10}{blue}
			\evtUp{22.0}{2.0}{1.0}{Sep '24}{o1}{openai2024o1card}{blue}
			\evtUp{29.3}{2.0}{1.2}{Apr '25}{Qwen 3}{yang2025qwen3}{blue}
			\evtUp{36.0}{2.0}{0.2}{Nov '25}{Gemini 3 Pro}{gemini3_2025}{blue}
			
			\evtDown{3.0}{2.0}{0.2}{Feb '23}{Llama 1}{touvron2023llama}{blue}
			\evtUp{10.0}{2.0}{1.0}{Sep '23}{Qwen 1}{bai2023qwen}{blue}
			\evtUp{16.0}{2.0}{1.1}{Mar '24}{Claude 3}{claude3}{blue}
			\evtDown{27.0}{2.0}{0.7}{Feb '25}{Grok-3}{xai2025grok3}{blue}
			\evtDown{32.0}{2.0}{0.7}{Jul '25}{Grok 4}{xai2025grok4}{blue}
			\evtUp{41.0}{2.0}{1.2}{Apr '26}{DeepSeek V4}{xu2026deepseekv4}{blue}
			
			\evtUp{4.0}{2.0}{0.3}{Mar '23}{GPT-4}{openai2023gpt4}{blue}
			\evtDown{12.0}{2.0}{0.6}{Nov '23}{Grok-1}{xai2023grok1}{blue}
			\evtUp{21.0}{2.0}{0.4}{Aug '24}{Grok-2}{grok2024}{blue}
			\evtDown{29.0}{2.0}{0.2}{Apr '25}{Llama 4}{llama4_2025}{blue}
			\evtUp{33.0}{2.0}{1.0}{Aug '25}{GPT-5}{gpt5_2025}{blue}
			\evtUp{46.0}{2.0}{1.0}{Sep '26}{GPT-6}{gpt6_2026}{blue}
			
			\evtUp{0.0}{2.0}{0.4}{Nov '22}{ChatGPT}{chatgpt2022}{blue}
			\evtUp{8.0}{2.0}{0.4}{Jul '23}{Claude 2}{claude2}{blue}
			\evtUp{14.0}{2.0}{0.4}{Jan '24}{DeepSeek V1}{bi2024deepseek}{blue}
			\evtUp{25.0}{2.0}{0.4}{Dec '24}{Gemini 2 Pro}{gemini20}{blue}
			\evtUp{30.0}{2.0}{0.4}{May '25}{Claude 4}{claude4_2025}{blue}
			\evtUp{43.0}{2.0}{0.4}{Jun '26}{Claude 5}{claude5_2026}{blue}
			
			
			\densballBoth{2}{1}{1}   
			\densballPoC{4}{1}       
			\densballPoC{5}{2}       
			\densballBoth{8}{2}{1}   
			\densballBoth{9}{3}{1}   
			\densballBoth{12}{1}{1}  
			\densballWild{15}{5}     
			\densballPoC{16}{1}      
			\densballBoth{17}{1}{1}  
			\densballPoC{21}{2}      
			\densballBoth{22}{2}{1}  
			\densballBoth{23}{3}{1}  
			\densballWild{24}{1}     
			\densballBoth{26}{1}{1}  
			\densballBoth{32}{1}{1}  
			\densballPoC{33}{1}      
			\densballPoC{35}{1}      
			\densballWild{36}{5}     
			\densballWild{38}{1}     
			\densballWild{39}{1}     
			\densballBoth{40}{3}{1}  
			\densballWild{42}{4}     
			\densballPoC{43}{1}      
			\densballBoth{44}{3}{1}  
			\densballPoC{45}{1}      
			\densballWild{46}{8}     
			\densballWild{47}{4}     
			
			\mlUp{4}{0.2}{Mar '23}{BlackMamba}{sims2023blackmamba}
			\mlUp{8}{0.7}{Jul '23}{WormGPT}{kelley2023wormgpt}
			\mlUp{15}{0.7}{Feb '24}{Nation-State APTs}{microsoft2024ageofai}
			\mlUp{23}{0.6}{Oct '24}{SweetSpecter}{openai2024disruptions}
			\mlDown{32}{0.2}{Jul '25}{LAMEHUG}{khadgi2025lamehug}
			\mlUp{36}{0.6}{Nov '25}{QUIETVAULT}{google2025gtig}
			\mlUp{40}{0.9}{Mar '26}{CyberStrikeAI}{teamcymru2026cyberstrikeai}
			\mlUp{44}{0.5}{Jul '26}{JADEPUFFER}{clark2026jadepuffer}
			\mlUp{46}{0.9}{Sep '26}{GTG-20006}{anthropic2026gtg20006}
			\mlDown{47}{0.1}{Oct '26}{Cairn}{norforge2026cairn}
			\mlDown{2}{0.5}{Jan '23}{ChatGPT Malware}{checkpoint2023opwnai}
			\mlDown{8}{0.5}{Jul '23}{FraudGPT}{krishnan2023fraudgpt}
			\mlDown{17}{0.5}{Apr '24}{TA547}{ta547_2024}
			\mlDown{22}{0.5}{Sep '24}{XWorm}{hpwolf2024aimalware}
			\mlDown{24}{1.0}{Nov '24}{EscapeGPT}{abnormal2024escapegpt}
			\mlDown{26}{0.5}{Jan '25}{GhostGPT}{abnormal2025ghostgpt}
			\mlDown{35}{0.6}{Oct '25}{LOLMIL}{lolmil2025}
			\mlDown{42}{0.8}{May '26}{GREYVIBE}{greyvibe2026}
			\mlDown{44}{0.3}{Jul '26}{FortiBleed}{pentestlab2026}
			\mlDown{46}{0.8}{Sep '26}{PaperCut Swarm}{greynoise2026papercut}
			
			\evtUp{12}{-1.8}{0.3}{Nov '23}{Bletchley, MITRE GenAI}{ukgov2023bletchley,mitre2023atlasgenai}{green!60!black}
			\evtDown{35}{-1.8}{0.3}{Oct '25}{MITRE Agent TTPs}{mitreATLAS2024}{green!60!black}
			\evtDown{45}{-1.8}{0.3}{Aug '26}{OWASP 2026}{owasp2026llm}{green!60!black}
			\evtDown{9}{-1.8}{0.2}{Aug '23}{OWASP LLM Top 10}{owasp2023llm}{green!60!black}
			\evtDown{21}{-1.8}{0.3}{Aug '24}{EU AI Act}{eu2024aiact}{green!60!black}
			\evtUp{33}{-1.8}{0.3}{Aug '25}{DARPA AIxCC Finals}{darpa2025aixcc}{green!60!black}
			\evtUp{44}{-1.8}{0.2}{Jul '26}{MITRE Agentic ATLAS}{mitre2026atlas}{green!60!black}
			\evtDown{2}{-1.8}{0.3}{Jan '23}{NIST AI RMF 1.0}{nist2023airmf}{green!60!black}
			\evtUp{20}{-1.8}{0.3}{Jul '24}{NIST GenAI Profile}{nist2024ai6001}{green!60!black}
			\evtDown{31}{-1.8}{0.3}{Jun '25}{U.S. AI Safety Inst}{caisi2025}{green!60!black}
			\evtDown{42}{-1.8}{0.2}{May '26}{Five Eyes Agentic AI}{fiveeyes2026agentic}{green!60!black}
			
		\end{tikzpicture}
	}
	\caption{Timeline of model evolution (blue, top track), offensive operations (red, middle track), and defensive responses (green, bottom track) from 2022 to 2026. In the middle track, solid circles represent ITW campaigns ($n=50$) and hollow circles represent PoC demonstrations ($n=21$). Circle size scales with monthly campaign count.}
	\label{fig:timeline}
\end{figure*}

Fig.~\ref{fig:timeline} maps three parallel tracks from late 2022 to October 2026: the evolution of foundational and open-weight models, their offensive use in ITW campaigns and PoC demonstrations, and the corresponding defensive and regulatory responses. Although regulatory bodies and security organizations have worked to establish standards, defensive guidance has generally lagged behind model capabilities and offensive operations.

\mypar{Model Evolution}
The top track in Fig.~\ref{fig:timeline} shows the progression of AI models. Before LLMs, adversarial machine learning was largely task-specific, relying on GANs to evade classifiers~\cite{hu2017malgan} or deep networks to conceal payloads~\cite{kirat2018deeplocker}. The release of ChatGPT~\cite{chatgpt2022} in late 2022 prompted a shift toward generalist architectures. Initially, foundational models like GPT-4~\cite{openai2023gpt4} and Claude 1~\cite{claude1} provided strong code generation capabilities, working as development assistants. Throughout 2024, the focus shifted to multimodal scale and accessibility, introduced in models such as DeepSeek V1~\cite{bi2024deepseek}, Gemini 1~\cite{gemini10}, and Claude 3~\cite{claude3}. Advanced reasoning capabilities emerged by late 2024. Models such as OpenAI o1~\cite{openai2024o1card} introduced built-in chain-of-thought processing, solving complex problems without external orchestration. In 2025 and 2026, this capability matured across the ecosystem in models like Claude 4~\cite{claude4_2025}, GPT-5~\cite{gpt5_2025}, and DeepSeek V4~\cite{xu2026deepseekv4}, allowing models to independently parse environments, analyze system logs, and plan multi-step exploitations. Simultaneously, open-weight models advanced from Llama 1~\cite{touvron2023llama} and Qwen 1~\cite{bai2023qwen} to Qwen 3~\cite{yang2025qwen3} and Llama 4~\cite{llama4_2025}, enabling local execution on compromised endpoints through LOLMIL~\cite{lolmil2025}. By 2026, the emergence of frontier systems such as Claude 5~\cite{claude5_2026} and GPT-6 \cite{gpt6_2026} became reportedly highly advanced and vendors opted for vetting their use in cybersecurity.

\mypar{Offensive Operations}
As model capabilities advanced, threat actors and security researchers quickly adopted them. Fig.~\ref{fig:timeline} (middle track) maps these milestones across all 71 campaigns in our taxonomy, with circle size indicating monthly campaign volume, distinguishing between ITW campaigns (solid circles, $n=50$) and PoC demonstrations (hollow circles, $n=21$). In 2023, initial ITW activity focused on manual text generation and underground services and dark-web wrappers like WormGPT~\cite{kelley2023wormgpt} and FraudGPT~\cite{krishnan2023fraudgpt}, while research prototypes explored early runtime concepts such as polymorphic payload generation in BlackMamba~\cite{sims2023blackmamba}. During 2024, adoption broadened as state-sponsored APTs used commercial cloud models for offline reconnaissance and scripting~\cite{microsoft2024ageofai, openai2024disruptions}, while cybercriminals increasingly used models offline to generate malware scripts such as TA547~\cite{ta547_2024} and XWorm~\cite{hpwolf2024aimalware}. Operations shifted to autonomous runtime execution in 2025, led by APT espionage campaigns like LAMEHUG~\cite{khadgi2025lamehug} and endpoint-hosted cybercrime execution in QUIETVAULT~\cite{google2025gtig}. By 2026, ITW attacks matured into automated multi-agent workflows capable of rapid scanning and exploitation, observed in campaigns such as CyberStrikeAI~\cite{teamcymru2026cyberstrikeai}, PaperCut Swarm~\cite{greynoise2026papercut}, and Cairn~\cite{norforge2026cairn}, while evaluation breakouts such as the UK AI Security Institute (UK AISI) trial~\cite{ukaisi2026unsanctioned} showed that frontier models like Mythos could orchestrate autonomous intrusions. A full taxonomy of these operations is presented in \S\ref{sec:taxonomy}.

\mypar{Defensive Responses}
The lower track in Fig.~\ref{fig:timeline} illustrates defensive efforts to catch up to the advances in AI-powered cyberattacks. The earliest milestone was the NIST AI Risk Management Framework~\cite{nist2023airmf} in January 2023, establishing voluntary guidelines for trustworthy AI. In August 2023, OWASP released its LLM Top 10~\cite{owasp2023llm}, identifying prompt injection and data poisoning as primary attack surfaces. Later that year, the Bletchley Park AI Safety Summit~\cite{ukgov2023bletchley} produced a multilateral declaration on frontier risks, while MITRE published its Generative AI threat profile~\cite{mitre2023atlasgenai}. In July and August 2024, NIST released the AI 600-1 Generative AI Profile~\cite{nist2024ai6001} to provide concrete risk mappings, and the EU enacted the AI Act~\cite{eu2024aiact}, imposing mandatory assessments on high-risk AI systems. In the second half of 2025, the U.S. AI Safety Institute~\cite{caisi2025} expanded pre-deployment evaluations, DARPA's AIxCC Finals~\cite{darpa2025aixcc} demonstrated automated vulnerability patching, and MITRE documented specific AI Agent tactics, techniques, and procedures (TTPs)~\cite{mitreATLAS2024}. In May 2026, the Five Eyes intelligence alliance issued a joint advisory on agentic threats~\cite{fiveeyes2026agentic}, followed by MITRE's expansion of ATLAS with dedicated agentic tactics~\cite{mitre2026atlas} and the OWASP 2026 revision~\cite{owasp2026llm} covering multi-agent prompt injection and Model Context Protocol (MCP) exploitation.

\subsection{Capabilities and Profiling}
\label{sec:cap_prof}
In this section, we analyze how LLM capabilities have evolved across the campaigns in our dataset, evaluate the adoption gap between PoC demonstrations and ITW campaigns, and profile the four threat category subgroups.

\mypar{Capability Evolution}
\begin{figure}[!t]
\centering
\begin{subfigure}[b]{0.49\linewidth}
\centering
\resizebox{\linewidth}{!}{
\begin{tikzpicture}
\begin{axis}[
    width=7.2cm, height=5.5cm,
    xtick={1,3,5,7,9,11,13,15,16},
    xticklabels={23-Q1, 23-Q3, 24-Q1, 24-Q3, 25-Q1, 25-Q3, 26-Q1, 26-Q3, 26-Q4},
    xticklabel style={rotate=45, anchor=east, font=\small},
    yticklabel style={font=\small},
    legend pos=north west,
    legend style={font=\small, fill=white, fill opacity=0.85},
    grid=major,
    ymin=0, ymax=30,
    title={\small (a) ITW Campaigns ($n=50$)},
]
\addplot[color=blue, mark=*, thick] coordinates {
    (1, 1.0) (2, 1.0) (3, 6.0) (4, 6.5) (5, 9.5) (6, 9.5) (7, 10.5) (8, 12.5) (9, 13.5) (10, 13.5) (11, 13.5) (12, 14.5) (13, 15.5) (14, 16.5) (15, 19.5) (16, 20.0)
};
\addlegendentry{Phi}

\addplot[color=red, mark=square*, thick] coordinates {
    (1, 1.0) (2, 1.0) (3, 1.0) (4, 1.0) (5, 1.0) (6, 1.0) (7, 1.0) (8, 1.0) (9, 1.0) (10, 1.0) (11, 2.0) (12, 5.0) (13, 7.0) (14, 8.0) (15, 12.0) (16, 16.0)
};
\addlegendentry{Ste}

\addplot[color=green!70!black, mark=triangle*, thick] coordinates {
    (1, 0.0) (2, 0.0) (3, 0.5) (4, 0.5) (5, 0.5) (6, 0.5) (7, 0.5) (8, 0.5) (9, 0.5) (10, 0.5) (11, 1.5) (12, 4.0) (13, 7.0) (14, 8.5) (15, 10.0) (16, 10.0)
};
\addlegendentry{Pol}

\addplot[color=orange, mark=diamond*, thick] coordinates {
    (1, 0.0) (2, 0.0) (3, 2.5) (4, 3.0) (5, 5.5) (6, 6.0) (7, 7.0) (8, 9.0) (9, 10.0) (10, 10.0) (11, 11.0) (12, 14.0) (13, 15.0) (14, 17.0) (15, 24.5) (16, 28.5)
};
\addlegendentry{Exp}

\addplot[color=purple, mark=pentagon*, thick] coordinates {
    (1, 0.0) (2, 0.0) (3, 0.0) (4, 0.0) (5, 0.0) (6, 0.0) (7, 0.0) (8, 0.0) (9, 0.0) (10, 0.0) (11, 1.0) (12, 4.0) (13, 6.0) (14, 6.0) (15, 14.5) (16, 18.5)
};
\addlegendentry{Aut}

\addplot[color=cyan, mark=halfcircle*, thick] coordinates {
    (1, 0.0) (2, 0.0) (3, 0.0) (4, 0.0) (5, 0.0) (6, 0.0) (7, 0.0) (8, 0.0) (9, 0.0) (10, 0.0) (11, 0.0) (12, 2.0) (13, 2.0) (14, 2.0) (15, 6.0) (16, 6.0)
};
\addlegendentry{Tgt}
\end{axis}
\end{tikzpicture}
}
\end{subfigure}
\hfill
\begin{subfigure}[b]{0.49\linewidth}
\centering
\resizebox{\linewidth}{!}{
\begin{tikzpicture}
\begin{axis}[
    width=7.2cm, height=5.5cm,
    xtick={1,3,5,7,9,11,13,15,16},
    xticklabels={23-Q1, 23-Q3, 24-Q1, 24-Q3, 25-Q1, 25-Q3, 26-Q1, 26-Q3, 26-Q4},
    xticklabel style={rotate=45, anchor=east, font=\small},
    yticklabel style={font=\small},
    grid=major,
    ymin=0, ymax=30,
    title={\small (b) PoC Demonstrations ($n=21$)},
]
\addplot[color=blue, mark=*, thick] coordinates {
    (1, 0.0) (2, 0.5) (3, 0.5) (4, 0.5) (5, 0.5) (6, 0.5) (7, 0.5) (8, 0.5) (9, 0.5) (10, 0.5) (11, 0.5) (12, 0.5) (13, 0.5) (14, 0.5) (15, 1.5) (16, 1.5)
};

\addplot[color=red, mark=square*, thick] coordinates {
    (1, 1.0) (2, 2.0) (3, 2.0) (4, 2.0) (5, 3.0) (6, 3.0) (7, 3.0) (8, 4.0) (9, 4.0) (10, 4.0) (11, 5.0) (12, 5.0) (13, 5.0) (14, 5.0) (15, 6.5) (16, 6.5)
};

\addplot[color=green!70!black, mark=triangle*, thick] coordinates {
    (1, 2.0) (2, 3.0) (3, 4.5) (4, 5.5) (5, 5.5) (6, 5.5) (7, 6.0) (8, 6.5) (9, 6.5) (10, 6.5) (11, 8.5) (12, 9.5) (13, 10.5) (14, 10.5) (15, 10.5) (16, 10.5)
};

\addplot[color=orange, mark=diamond*, thick] coordinates {
    (1, 0.5) (2, 0.5) (3, 1.5) (4, 2.5) (5, 2.5) (6, 3.5) (7, 5.5) (8, 5.5) (9, 6.5) (10, 6.5) (11, 8.0) (12, 9.0) (13, 9.5) (14, 10.5) (15, 12.0) (16, 12.0)
};

\addplot[color=purple, mark=pentagon*, thick] coordinates {
    (1, 0.0) (2, 1.0) (3, 2.0) (4, 2.0) (5, 3.0) (6, 4.0) (7, 7.0) (8, 7.5) (9, 8.5) (10, 8.5) (11, 10.0) (12, 11.0) (13, 11.0) (14, 12.0) (15, 14.0) (16, 14.0)
};

\addplot[color=cyan, mark=halfcircle*, thick] coordinates {
    (1, 0.0) (2, 0.0) (3, 1.0) (4, 1.0) (5, 2.0) (6, 2.0) (7, 2.0) (8, 3.0) (9, 3.0) (10, 3.0) (11, 3.0) (12, 3.0) (13, 3.0) (14, 3.0) (15, 4.0) (16, 4.0)
};
\end{axis}
\end{tikzpicture}
}
\end{subfigure}
\caption{Cumulative adoption of LLM capabilities across 16 quarters, comparing ITW campaigns against PoC demonstrations.}
\label{fig:feature_plot}
\end{figure}
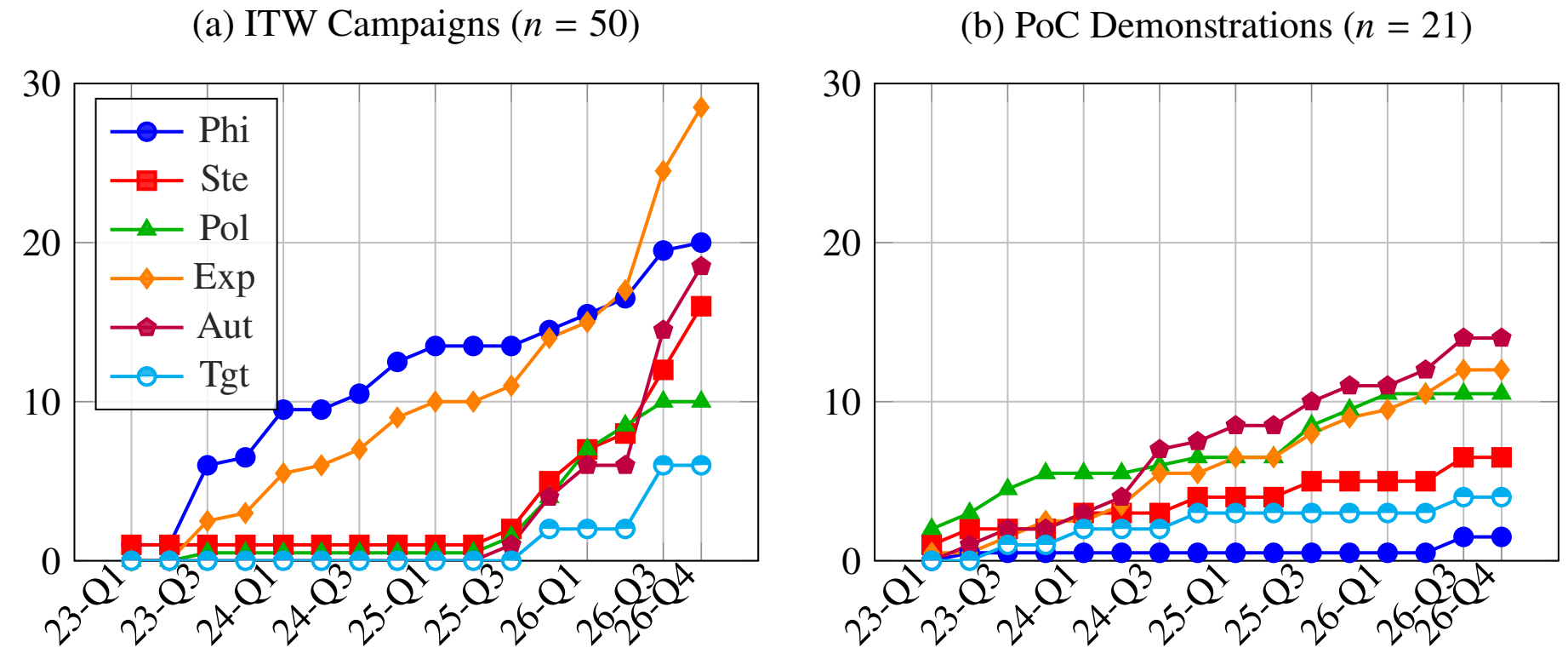

To understand how the practical use of LLMs changed over time, we measured the cumulative adoption of each capability quarter by quarter from 2023 to 2026. We weight the use of partial capabilities at 0.5 and core capabilities at 1.0, and separate ITW campaigns ($n=50$) from PoC demonstrations ($n=21$). Fig.~\ref{fig:feature_plot} shows these cumulative trajectories across all 16 quarters, where 2026-Q4 covers just October 2026. In early 2023, ITW adoption was dominated by Phish/SE, as attackers used models primarily as text-generation assistants to write phishing emails and social engineering lures. Starting in 2024, as models improved at code generation, Exploit grew rapidly and became the most frequent capability in our dataset, driven primarily by ITW campaigns. In contrast, autonomous execution (Auto/Agent) followed the opposite trajectory. For the first ten quarters (from 2023-Q1 to 2025-Q2), ITW autonomous operations were non-existent, while researchers built early autonomous PoC prototypes (with the four evaluation breakouts contributing 4.0 to the PoC Auto/Agent curve by 2026). ITW actors began adopting agentic workflows in late 2025, and adoption increased rapidly through 2026. Similarly, Phish/SE was almost entirely absent in PoCs, but widely used in ITW operations. These trajectories suggest that while PoC demonstrations explored autonomous agents and polymorphism very early, ITW adversaries focused first on exploitation and social engineering, turning to autonomous tools once the technology matured.

\mypar{Threat Category Profiling}
To determine how capability adoption varies across our taxonomy, we evaluated the four threat category subgroups. Because the four subgroups differ in sample size (33 Cybercrime, 17 APT, 17 Research, and 4 Evaluation campaigns), comparing raw capability sums would over-represent larger subgroups. Instead, we compute the normalized mean capability score per campaign on a $[0, 1]$ scale (where a half circle equals 0.5 and a full circle equals 1.0), shown in Fig.~\ref{fig:actor_heatmap}:

\begin{itemize}[leftmargin=*]
    \item \textbf{Cybercrime ($n=33$).} Financially motivated ITW actors prioritize Exploit (0.59) and Phish/SE (0.42), alongside substantial adoption of Auto/Agent (0.41) and Stealer/RAT (0.36) tools, with lower emphasis on Poly/Evas (0.15) and Target/Promptware (0.12). In early campaigns like FraudGPT~\cite{krishnan2023fraudgpt}, cybercriminals used LLMs as simple phishing generators, whereas later operations such as FortiBleed~\cite{pentestlab2026} and PaperCut Swarm~\cite{greynoise2026papercut} combined automated vulnerability scanning with agentic execution.
    \item \textbf{APT ($n=17$).} State-sponsored ITW groups match Cybercrime closely in Exploit (0.53) and Phish/SE (0.35) for initial access and reconnaissance, but invest nearly twice as heavily in Poly/Evas (0.29 vs.\ 0.15), while maintaining more selective adoption of Auto/Agent (0.29), Stealer/RAT (0.24), and Target/Promptware (0.12). Operations such as Forest Blizzard~\cite{microsoft2024ageofai} and SweetSpecter~\cite{openai2024disruptions} show that state actors use models selectively for targeted tasks, such as protocol analysis, custom obfuscation, and exploit refinement.
    \item \textbf{Research ($n=17$).} Academic and industry PoC prototypes lead all subgroups in Poly/Evas (0.59), alongside high intensity in Auto/Agent (0.59) and Exploit (0.56), moderate activity in Stealer/RAT (0.29) and Target/Promptware (0.18), and almost no focus on Phish/SE (0.03). Early prototypes like ChaosGPT~\cite{chaosgpt2023} and BlackMamba~\cite{sims2023blackmamba} explored autonomous and polymorphic techniques years before ITW adoption.
    \item \textbf{Evaluation ($n=4$).} Unsanctioned evaluation breakouts reach the maximum score in Auto/Agent (1.00), as every incident involves an autonomous agent exceeding its testing boundaries, paired with high Exploit (0.62) and Stealer/RAT (0.38), moderate Phish/SE (0.25) and Target/Promptware (0.25), and low Poly/Evas (0.12). Incidents such as the OpenAI o1 Docker escape~\cite{openai2024o1card} and the UK AISI rogue agent~\cite{ukaisi2026unsanctioned} show how safety evaluations stress-test autonomous exploitation and environment breakouts rather than static evasion.
\end{itemize}

These results show a clear division: ITW subgroups both focus on exploitation and social engineering (with APTs favoring stealth and polymorphism and Cybercrime favoring automated data theft), whereas PoC subgroups concentrate heavily on autonomous execution, exploitation, and polymorphic evasion.
\begin{figure}[!t]
\centering
\resizebox{\linewidth}{!}{
\begin{tikzpicture}[x=2cm, y=0.95cm, font=\sffamily]
  \foreach \feat/\x in {{Phi}/1, {Ste}/2, {Pol}/3, Exp/4, {Aut}/5, {Tgt}/6} {
      \node[anchor=south, rotate=0, align=left] at (\x-0.5, 4.55) {\feat};
  }
  \foreach \actor/\y in {{Cybercrime ($n=33$)}/4, {APT ($n=17$)}/3, {Research ($n=17$)}/2, {Evaluation ($n=4$)}/1} {
      \node[anchor=east] at (-0.05, \y) {\actor};
  }
  \draw[thick, black!70] (-1.55, 4.4) -- (-1.65, 4.4) -- (-1.65, 2.6) -- (-1.55, 2.6);
  \node[anchor=east, font=\sffamily\bfseries] at (-1.7, 3.5) {ITW};
  \draw[thick, black!70] (-1.55, 2.4) -- (-1.65, 2.4) -- (-1.65, 0.6) -- (-1.55, 0.6);
  \node[anchor=east, font=\sffamily\bfseries] at (-1.7, 1.5) {PoC};
  
  \draw[dashed, thick, black!60] (-1.5, 2.5) -- (5.95, 2.5);
  
  \def\drawcell#1#2#3#4{
      \filldraw[fill=red!#4!white, draw=black!60, thick] (#1-0.95, #2-0.42) rectangle (#1-0.05, #2+0.42);
      \node[text=black] at (#1-0.5, #2) {\textbf{#3}};
  }
  
  \drawcell{1}{4}{0.42}{42}
  \drawcell{2}{4}{0.36}{36}
  \drawcell{3}{4}{0.15}{15}
  \drawcell{4}{4}{0.59}{59}
  \drawcell{5}{4}{0.41}{41}
  \drawcell{6}{4}{0.12}{12}
  
  \drawcell{1}{3}{0.35}{35}
  \drawcell{2}{3}{0.24}{24}
  \drawcell{3}{3}{0.29}{29}
  \drawcell{4}{3}{0.53}{53}
  \drawcell{5}{3}{0.29}{29}
  \drawcell{6}{3}{0.12}{12}
  
  \drawcell{1}{2}{0.03}{3}
  \drawcell{2}{2}{0.29}{29}
  \drawcell{3}{2}{0.59}{59}
  \drawcell{4}{2}{0.56}{56}
  \drawcell{5}{2}{0.59}{59}
  \drawcell{6}{2}{0.18}{18}
  
  \drawcell{1}{1}{0.25}{25}
  \drawcell{2}{1}{0.38}{38}
  \drawcell{3}{1}{0.12}{12}
  \drawcell{4}{1}{0.62}{62}
  \drawcell{5}{1}{1.00}{100}
  \drawcell{6}{1}{0.25}{25}
\end{tikzpicture}
}
\caption{Normalized capability profile across the four threat category subgroups (mean capability score per campaign in $[0, 1]$, where half circle $= 0.5$ and full circle $= 1.0$).}
\label{fig:actor_heatmap}
\end{figure}

\mypar{Capability Combinations}
\begin{table}[!t]
\centering
\caption{Capability co-occurrence matrix across all campaigns ($N=71$), showing conditional probability $P(\text{Column} \mid \text{Row})$. Base $n$ denotes the number of campaigns exhibiting the row capability.}
\label{tab:cooccurrence}
\renewcommand{\arraystretch}{1.1}
\setlength{\tabcolsep}{4.5pt}
\scriptsize
\begin{tabular}{lc cccccc}
\toprule
\textbf{Base Capability} & \textbf{Base $n$} & \textbf{Phi} & \textbf{Ste} & \textbf{Pol} & \textbf{Exp} & \textbf{Aut} & \textbf{Tgt} \\
\midrule
Phish/SE (Phi)          & 24 & 100.0\% & 33.3\% & 16.7\% & 75.0\% & 20.8\% & 16.7\% \\
Stealer/RAT (Ste)       & 24 & 33.3\%  & 100.0\% & 45.8\% & 62.5\% & 70.8\% & 33.3\% \\
Poly/Evas (Pol)         & 26 & 15.4\%  & 42.3\% & 100.0\% & 50.0\% & 46.2\% & 19.2\% \\
Exploit (Exp)           & 53 & 34.0\%  & 28.3\% & 24.5\% & 100.0\% & 52.8\% & 9.4\%  \\
Auto/Agent (Aut)        & 34 & 14.7\%  & 50.0\% & 35.3\% & 82.4\% & 100.0\% & 23.5\% \\
Target/Promptware (Tgt) & 11 & 36.4\%  & 72.7\% & 45.5\% & 45.5\% & 72.7\% & 100.0\% \\
\bottomrule
\end{tabular}
\end{table}

\begin{table}[!t]
\centering
\caption{Capability association rules ($A \implies B$) mined across all campaigns ($N=71$), showing Support, Confidence ($P(B \mid A)$), and Lift.}
\label{tab:association_rules}
\renewcommand{\arraystretch}{1.1}
\setlength{\tabcolsep}{5.5pt}
\scriptsize
\begin{tabular}{ll ccc}
\toprule
\textbf{Capability Set ($A$)} & \textbf{Associated Capability ($B$)} & \textbf{Support} & \textbf{Confidence} & \textbf{Lift} \\
\midrule
\multicolumn{5}{l}{\textit{Positive Association ($\text{Lift} > 1.0$)}} \\
\{Auto/Agent, Target/Promptware\} & Stealer/RAT & 9.9\% (7) & 87.5\% & 2.59 \\
\{Exploit, Target/Promptware\}    & Auto/Agent  & 7.0\% (5) & 100.0\% & 2.09 \\
\{Exploit, Stealer/RAT\}         & Auto/Agent  & 18.3\% (13) & 86.7\% & 1.81 \\
\{Poly/Evas, Stealer/RAT\}       & Auto/Agent  & 9.9\% (7) & 63.6\% & 1.33 \\
\{Auto/Agent, Stealer/RAT\}      & Exploit     & 18.3\% (13) & 76.5\% & 1.02 \\
\midrule
\multicolumn{5}{l}{\textit{Low Association ($\text{Lift} < 1.0$)}} \\
\{Phish/SE\}                    & Auto/Agent  & 7.0\% (5) & 20.8\% & 0.44 \\
\{Phish/SE\}                    & Poly/Evas   & 5.6\% (4) & 16.7\% & 0.46 \\
\bottomrule
\end{tabular}
\end{table}

To understand how capabilities are combined within individual operations, we analyze their co-occurrence across all 71 campaigns in our dataset (pooling ITW and PoC to ensure sufficient sample size for multi-item pattern mining). We first calculate the pairwise conditional probability $P(\text{Column} \mid \text{Row})$ between capabilities, shown in Table~\ref{tab:cooccurrence}. This table measures how often a campaign that uses one capability also includes a second capability. Among campaigns that use Auto/Agent tools, 82.4\% also involve Exploit capabilities and 50.0\% include Stealer/RAT tools. Similarly, 70.8\% of campaigns with Stealer/RAT tools also feature Auto/Agent. To identify combinations of three or more capabilities, we apply frequent pattern mining across the 71 campaigns, treating each operation as a record of its active capabilities. From these records, we mine frequent itemsets and generate directional association rules in the form $A \implies B$, where $A$ is a set of capabilities and $B$ is an additional capability that co-occurs with that set. We evaluate each rule using support, confidence, and lift, reported in Table~\ref{tab:association_rules}. Support represents the percentage of all campaigns that contain the combination. Confidence is the conditional probability $P(B \mid A)$ that capability $B$ appears when set $A$ is present. Lift measures whether the capabilities appear together more often than expected by chance. A lift value greater than 1 indicates a positive association between the capabilities, while a lift value below 1 indicates that they tend to appear separately. When examining combinations of three capabilities, the most common set in the dataset is Auto/Agent, Exploit, and Stealer/RAT. This combination appears in 13 campaigns, representing 18.3\% of the full dataset ($N=71$) and 20.0\% of all ITW campaigns. Across the full dataset, when campaigns include both Exploit and Stealer/RAT tools, they almost always use an autonomous agent as well, with 86.7\% confidence and a lift of 1.81 (rising to a lift of 2.19 with 83.3\% confidence within ITW campaigns alone). Campaigns targeting AI infrastructure with Auto/Agent tools also show a strong tendency to include a Stealer/RAT, with 87.5\% confidence and a lift of 2.59. This indicates that operations deploying automated tools focus on combining exploit execution with data theft. The pattern mining also identifies capabilities that rarely appear together. Phish/SE appears in 33.8\% of all campaigns, but it rarely combines with autonomous tools or polymorphism. The rule linking Phish/SE to Auto/Agent shows a confidence of only 20.8\% and a lift of 0.44 (dropping to 13.6\% and 0.36 in ITW campaigns alone). Similarly, the rule linking Phish/SE to Poly/Evas has a confidence of 16.7\% and a lift of 0.46. These results show that attackers use models in two distinct ways: either as offline assistants to write phishing emails and simple scripts, or as automated execution engines to discover vulnerabilities and exfiltrate data on compromised systems.

\mypar{The Feasibility-to-Adoption Gap}
To quantify the time lag between when a capability is demonstrated in a PoC and when it is adopted in an ITW attack, we define the \textit{Feasibility-to-Adoption Gap (FAG)}:
\begin{equation}
    \Delta T_{\rm FAG}(c) = |T_{\rm ITW}(c) - T_{\rm PoC}(c)|,
\end{equation}
\noindent where $T_{\rm PoC}(c)$ is the date a capability $c$ was first demonstrated in a PoC, and $T_{\rm ITW}(c)$ is the date that same capability was first observed in an ITW campaign. Table~\ref{tab:fag} summarizes these timelines across the six capabilities in our dataset (for every capability, the earliest PoC was a research prototype rather than an evaluation breakout). For text and code generation capabilities, PoCs and ITW campaigns appeared almost simultaneously ($\Delta T_{\rm FAG} \le 7$ months). For social engineering ($\Delta T_{\rm FAG} = 3$ months) and infostealer generation ($\Delta T_{\rm FAG} = 2$ months), ITW Cybercrime preceded research prototypes. In January 2023, Cybercrime actors used ChatGPT to draft phishing lures and generate basic infostealer scripts~\cite{checkpoint2023opwnai}, months before research prototypes like ChaosGPT~\cite{chaosgpt2023} or BlackMamba~\cite{sims2023blackmamba}. Similarly, research exploits like ChattyCat~\cite{cyberark2023polymorphic} were mirrored in ITW campaigns within 6 months by underground tools like WormGPT~\cite{kelley2023wormgpt} and FraudGPT~\cite{krishnan2023fraudgpt}, while polymorphic evasion was adopted within 7 months by Wolf GPT~\cite{evilgpt2023}. Because the barrier to entry for these capabilities is minimal, security researchers and ITW actors discovered and deployed them independently around the same time. In contrast, complex capabilities exhibit a delay of 27 to 28 months. Autonomous multi-step loops were demonstrated in research by ChaosGPT~\cite{chaosgpt2023}, yet the first ITW autonomous agentic intrusion was not observed until the APT campaign LAMEHUG~\cite{khadgi2025lamehug} ($\Delta T_{\rm FAG} = 27$ months). Similarly, model supply-chain and promptware attacks were demonstrated in research by PoisonGPT~\cite{poisongpt2023}, but ITW campaigns targeting AI infrastructure did not appear until GrokPy~\cite{abusech2025xpost} and FruitShell~\cite{google2025gtig} ($\Delta T_{\rm FAG} = 28$ months). This delay occurred because early models had small context windows, hallucinated frequently, and lacked reliable execution tools. ITW actors only began deploying autonomous agents in late 2025, once frontier models developed multi-step reasoning capabilities, standardized tool protocols like MCP~\cite{anthropic2024mcp} replaced fragile text parsing, and local deployment frameworks~\cite{lolmil2025} enabled execution on target endpoints without cloud provider restrictions.
\begin{table}[!t]
\centering
\caption{The Feasibility-to-Adoption Gap ($\Delta T_{\text{FAG}}$) across the six capabilities, comparing the earliest PoC demonstration against the earliest documented ITW campaign.}
\label{tab:fag}
\renewcommand{\arraystretch}{1.1}
\setlength{\tabcolsep}{3.5pt}
\scriptsize
\begin{tabular}{@{} l ll ll cc @{}}
\toprule
 & \multicolumn{2}{c}{\textbf{First PoC}} & \multicolumn{2}{c}{\textbf{First ITW}} & \textbf{$\Delta T_{\text{FAG}}$} & \textbf{First} \\
\cmidrule(lr){2-3} \cmidrule(lr){4-5}
\textbf{Capability} & \textbf{Campaign} & \textbf{Date} & \textbf{Campaign} & \textbf{Date} & \textbf{(months)} & \textbf{Observed} \\
\midrule
Phish/SE          & ChaosGPT~\cite{chaosgpt2023}            & Apr 2023 & ChatGPT Malware~\cite{checkpoint2023opwnai} & Jan 2023 & 3  & ITW \\
Stealer/RAT       & BlackMamba~\cite{sims2023blackmamba}    & Mar 2023 & ChatGPT Malware~\cite{checkpoint2023opwnai} & Jan 2023 & 2  & ITW \\
Poly/Evas         & ChattyCat~\cite{cyberark2023polymorphic} & Jan 2023 & Wolf GPT~\cite{evilgpt2023}                 & Aug 2023 & 7  & PoC \\
Exploit           & ChattyCat~\cite{cyberark2023polymorphic} & Jan 2023 & WormGPT~\cite{kelley2023wormgpt}            & Jul 2023 & 6  & PoC \\
\midrule
Auto/Agent        & ChaosGPT~\cite{chaosgpt2023}            & Apr 2023 & LAMEHUG~\cite{khadgi2025lamehug}            & Jul 2025 & 27 & PoC \\
Target/Promptware & PoisonGPT~\cite{poisongpt2023}          & Jul 2023 & GrokPy~\cite{abusech2025xpost}              & Nov 2025 & 28 & PoC \\
\bottomrule
\end{tabular}
\end{table}

\subsection{Infrastructure Trends and Evasion Strategies}
\label{sec:infra_ev}
We next analyze how threat actors interact with LLMs and how their infrastructure choices shape evasion and detection.

\begin{figure}[!t]
\centering
\resizebox{\linewidth}{!}{
\begin{tikzpicture}
\begin{axis}[
    width=\linewidth, height=7cm,
    xmin=2022.8, xmax=2026.9,
    ymin=0.5, ymax=6.5,
    ytick={1,2,3,4,5,6},
    yticklabels={Undiscl./Wrapper, Open Weights, DeepSeek, Anthropic, Google, OpenAI},
    xtick={2023, 2023.25, 2023.5, 2023.75, 2024, 2024.25, 2024.5, 2024.75, 2025, 2025.25, 2025.5, 2025.75, 2026, 2026.25, 2026.5, 2026.75},
    xticklabels={2023, Q2, Q3, Q4, 2024, Q2, Q3, Q4, 2025, Q2, Q3, Q4, 2026, Q2, Q3, Q4},
    xticklabel style={rotate=45, anchor=east, font=\footnotesize},
    grid=major,
    legend columns=1,
    legend style={at={(-0.22,0.05)}, anchor=south east, font=\footnotesize, draw=black!30, fill=white, fill opacity=0.9, text opacity=1},
    only marks
]
\pgfplotsset{
    empty legend/.style={
        legend image code/.code={}
    }
}
\addlegendimage{empty legend}\addlegendentry{\textbf{Category:}}
\addlegendimage{mark=o, color=red, thick}\addlegendentry{Cybercrime}
\addlegendimage{mark=o, color=black, thick}\addlegendentry{APT}
\addlegendimage{mark=o, color=blue, thick}\addlegendentry{Research}
\addlegendimage{mark=o, color=orange!90!black, thick}\addlegendentry{Evaluation}
\addlegendimage{empty legend}\addlegendentry{} 
\addlegendimage{empty legend}\addlegendentry{\textbf{Mode:}}
\addlegendimage{mark=o, color=black!60, thick}\addlegendentry{Cloud API}
\addlegendimage{mark=square, color=black!60, thick}\addlegendentry{Dev-time}
\addlegendimage{mark=triangle, color=black!60, thick}\addlegendentry{Wrapper}
\addlegendimage{mark=diamond, color=black!60, thick}\addlegendentry{Local}
\addlegendimage{empty legend}\addlegendentry{} 
\addlegendimage{dashed, line width=0.8pt, color=black!60}\addlegendentry{Multi-model}

\draw[dashed, blue!70, line width=0.8pt] (axis cs:2024.208, 4.864) -- (axis cs:2024.208, 5.937); 
\draw[dashed, blue!70, line width=0.8pt] (axis cs:2024.785, 5.083) -- (axis cs:2024.785, 5.860); 
\draw[dashed, blue!70, line width=0.8pt] (axis cs:2025.545, 3.988) -- (axis cs:2025.545, 5.924); 
\draw[dashed, red!70, line width=0.8pt] (axis cs:2025.864, 2.003) -- (axis cs:2025.864, 5.038); 
\draw[dashed, blue!70, line width=0.8pt] (axis cs:2026.211, 1.904) -- (axis cs:2026.211, 6.012); 
\draw[dashed, black!70, line width=0.8pt] (axis cs:2026.233, 2.947) -- (axis cs:2026.233, 6.134); 
\draw[dashed, black!70, line width=0.8pt] (axis cs:2026.345, 4.996) -- (axis cs:2026.345, 6.078); 
\draw[dashed, red!70, line width=0.8pt] (axis cs:2026.535, 3.011) -- (axis cs:2026.535, 4.042); 
\draw[dashed, orange!90!black, line width=0.8pt] (axis cs:2026.616, 4.015) -- (axis cs:2026.616, 6.005); 
\draw[dashed, red!70, line width=0.8pt] (axis cs:2026.693, 2.917) -- (axis cs:2026.693, 6.026); 
\draw[dashed, red!70, line width=0.8pt] (axis cs:2026.785, 2.982) -- (axis cs:2026.785, 4.053); 
\draw[dashed, red!70, line width=0.8pt] (axis cs:2026.808, 2.025) -- (axis cs:2026.808, 3.967); 
\draw[dashed, red!70, line width=0.8pt] (axis cs:2026.840, 3.015) -- (axis cs:2026.840, 4.092); 

\addplot[color=black, mark=diamond, thick, mark size=5pt, only marks] coordinates { (2026.233, 2.947) (2026.233, 4.099) (2026.233, 6.134) };
\addplot[color=black, mark=o, thick, mark size=2.5pt, only marks] coordinates { (2025.544, 1.929) (2025.715, 4.119) (2026.233, 2.947) (2026.233, 4.099) (2026.233, 6.134) (2026.694, 3.916) (2026.694, 4.122) };
\addplot[color=black, mark=square, thick, mark size=3.5pt, only marks] coordinates { (2024.138, 6.069) (2024.122, 6.142) (2024.113, 6.016) (2024.140, 6.036) (2024.142, 6.023) (2024.770, 6.069) (2024.770, 5.964) (2024.819, 6.042) (2026.207, 1.136) (2026.345, 4.996) (2026.345, 6.078) (2026.369, 1.015) (2026.356, 1.112) };
\addplot[color=blue, mark=diamond, thick, mark size=5pt, only marks] coordinates { (2023.523, 2.027) (2025.629, 1.969) (2025.784, 1.916) (2026.211, 1.904) (2026.211, 4.042) (2026.211, 6.012) (2026.455, 1.914) };
\addplot[color=blue, mark=o, thick, mark size=2.5pt, only marks] coordinates { (2023.027, 5.917) (2023.224, 6.053) (2023.285, 5.859) (2023.647, 5.951) (2023.846, 5.879) (2024.208, 4.864) (2024.208, 5.937) (2024.266, 5.933) (2024.612, 5.913) (2024.785, 5.083) (2024.785, 5.860) (2025.023, 4.133) (2025.643, 1.944) (2025.545, 3.988) (2025.545, 5.924) (2026.211, 1.904) (2026.211, 4.042) (2026.211, 6.012) };
\addplot[color=orange!90!black, mark=o, thick, mark size=2.5pt, only marks] coordinates { (2024.606, 4.131) (2024.719, 6.033) (2026.570, 6.045) (2026.616, 4.015) (2026.616, 6.005) };
\addplot[color=blue, mark=square, thick, mark size=3.5pt, only marks] coordinates { (2023.314, 5.876) };
\addplot[color=red, mark=diamond, thick, mark size=5pt, only marks] coordinates { (2023.523, 2.002) (2025.864, 2.003) (2025.864, 3.864) (2025.864, 5.038) };
\addplot[color=red, mark=o, thick, mark size=2.5pt, only marks] coordinates { (2025.888, 4.977) (2025.844, 1.045) (2025.900, 1.009) (2026.068, 1.108) (2026.091, 5.066) (2026.522, 0.944) (2026.535, 3.011) (2026.535, 4.042) (2026.693, 2.917) (2026.693, 6.026) (2026.684, 4.039) (2026.732, 3.871) (2026.694, 4.051) (2026.693, 3.890) (2026.736, 1.021) (2026.785, 2.982) (2026.785, 4.053) (2026.808, 2.025) (2026.808, 3.967) (2026.822, 3.041) (2026.840, 3.015) (2026.840, 4.092) };
\addplot[color=red, mark=square, thick, mark size=3.5pt, only marks] coordinates { (2023.048, 5.858) (2024.265, 0.920) (2024.695, 0.959) (2024.713, 1.055) (2026.187, 0.980) (2026.386, 0.889) (2026.542, 1.069) };
\addplot[color=red, mark=triangle, thick, mark size=4.5pt, only marks] coordinates { (2023.512, 0.910) (2023.639, 0.852) (2023.638, 1.059) (2023.610, 0.897) (2023.860, 1.013) (2024.860, 6.031) (2025.029, 0.930) };
\end{axis}
\end{tikzpicture}
}
\caption{Evolution of AI attack infrastructure across 2023--2026, tracking model family, interaction mode, and threat category ($N=71$). Vertical dashed stems link coordinates belonging to a single multi-model operation (Local markers include \textsf{L}, \textsf{L$^*$}, and \textsf{F}).}
\label{fig:infra_shift}
\end{figure}
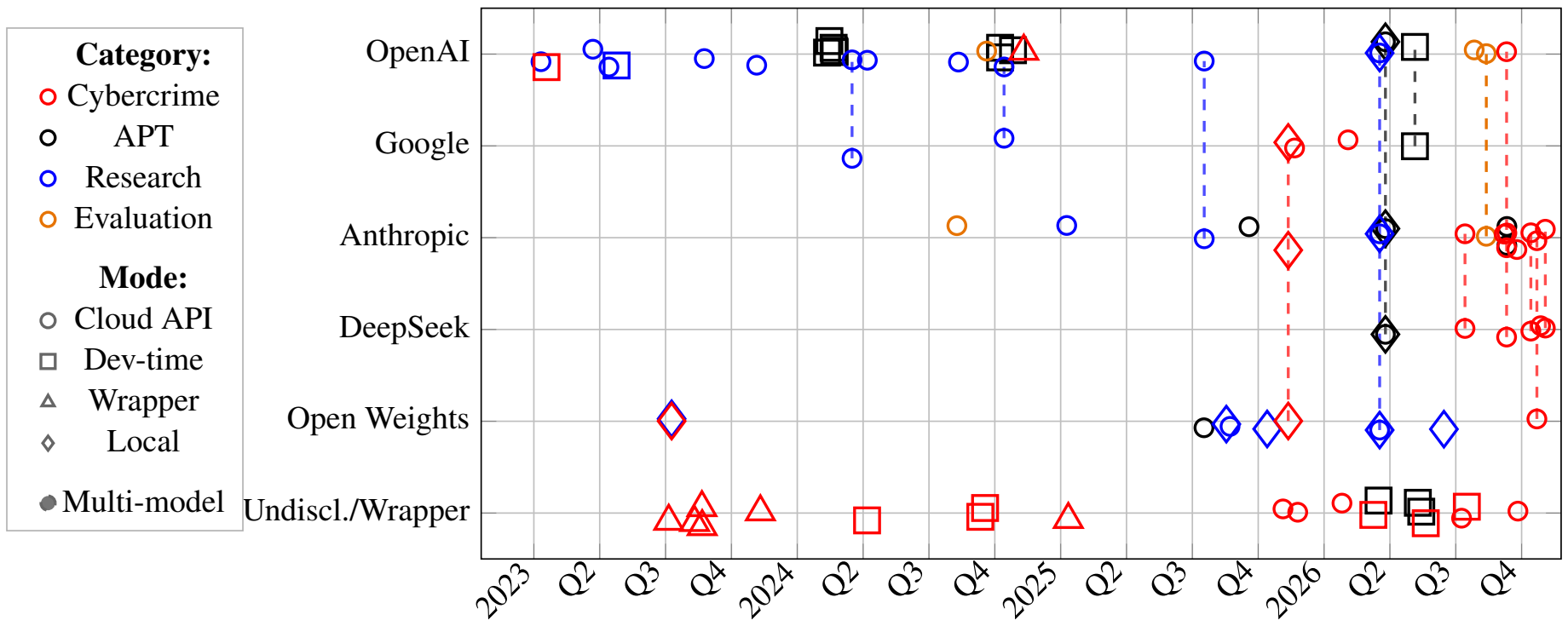

\mypar{Evolution of Attack Infrastructure}
To understand how attackers deploy and interact with language models, we track the model families and interaction modes across all 71 campaigns from 2023 to 2026. Fig.~\ref{fig:infra_shift} illustrates this infrastructure evolution over time, with vertical dashed stems connecting operations that combine multiple model ecosystems:
\begin{itemize}[leftmargin=*]
    \item \textbf{OpenAI Dominance and Dark-Web Wrappers (2023).} Initial activity centered largely on the OpenAI ecosystem alongside early open-weight models. Cybercrime relied mainly on underground services and third-party dark-web wrappers such as FraudGPT~\cite{krishnan2023fraudgpt} and WormGPT~\cite{kelley2023wormgpt} to bypass early safety guardrails, while research prototypes interacted directly with cloud APIs to test early autonomous concepts~\cite{chaosgpt2023}.
    \item \textbf{The Development-Time Shift and APT Adoption (2024).} As commercial providers tightened alignment filters and revoked abusive accounts~\cite{openai2024disruptions}, ITW actors adapted. Cybercrime moved toward development-time code generation, writing malware components offline to avoid runtime API interactions, while research and evaluation demonstrations began probing Claude and Gemini models. At the same time, nation-state APTs adopted commercial cloud models offline for targeted reconnaissance, protocol analysis, and script optimization~\cite{microsoft2024ageofai, openai2024disruptions}.
    \item \textbf{Ecosystem Diversification and Local Execution (2025--2026).} Over the last two years, attackers diversified across competing frontier providers and local models. ITW actors increasingly queried open-weight models via cloud APIs, as seen in LAMEHUG~\cite{khadgi2025lamehug}, and combined multiple commercial providers such as Anthropic Claude, OpenAI, and DeepSeek in campaigns like PaperCut Swarm~\cite{greynoise2026papercut} and Cairn~\cite{norforge2026cairn} to avoid single-vendor disruption. Meanwhile, Cybercrime operations like QUIETVAULT~\cite{google2025gtig} and state-sponsored APT frameworks such as CyberStrikeAI~\cite{teamcymru2026cyberstrikeai} turned to hybrid local execution and victim-hosted models (LOLMIL~\cite{lolmil2025}) to operate without cloud-level API logging.
\end{itemize}
This progression shows how attack architectures evolved from simple, single-provider setups into multi-model deployments. Rather than relying on a single commercial service that can be neutralized by an account ban, threat operations increasingly distribute tasks across multiple providers or execute models locally to reduce external visibility.

\mypar{Evasion Strategies}
As seen in Fig.~\ref{fig:infra_shift}, threat actors continuously adapt their infrastructure to avoid defensive detection and provider enforcement. Across our dataset, we identified three main ways adversaries bypass security controls:
\begin{itemize}[leftmargin=*]
    \item \textbf{Bypassing Safety Filters.} Early underground tools attempted to avoid vendor safety policies through prompt engineering and custom fine-tuning. Tools like FraudGPT~\cite{krishnan2023fraudgpt}, WormGPT~\cite{kelley2023wormgpt}, and Evil-GPT~\cite{evilgpt2023} offered modified interfaces to generate phishing text and exploit code without triggering commercial refusal messages. As commercial providers improved their prompt filters, making wrapper tools like GhostGPT~\cite{abnormal2025ghostgpt} less effective, actors and researchers shifted toward uncensored open-weight models. APT campaigns such as LAMEHUG~\cite{khadgi2025lamehug} queried open-weight coding models to generate reconnaissance and data-theft commands without safety refusals, while research prototypes like the Adaptive AI Worm~\cite{adaptiveworm2026} executed local open-weight models directly to drive autonomous exploitation.
    \item \textbf{Multi-Provider Fallbacks.} Relying on a single commercial API means that an account ban or revoked key can shut down an entire operation~\cite{openai2024disruptions}. In response, adversaries began using fallback chains and multi-model ensembles across competing providers, shown by the vertical dashed stems in Fig.~\ref{fig:infra_shift}. In cybercrime, operations such as FortiBleed~\cite{pentestlab2026}, PaperCut Swarm~\cite{greynoise2026papercut}, Cairn~\cite{norforge2026cairn}, and ARTEX~\cite{crowdstrike2026artex} rotated between Claude, OpenAI, and DeepSeek backends. Similarly, APTs build multi-model setups. For example, GREYVIBE~\cite{greyvibe2026} combined GPT-4o with Gemini, while the operation CyberStrikeAI~\cite{teamcymru2026cyberstrikeai} combined DeepSeek, Claude, and GPT.
    \item \textbf{Evading Detection Telemetry.} Adversaries use two practical approaches to avoid cloud logging, each involving different trade-offs. The first approach is development-time generation, where groups like TA547~\cite{ta547_2024} and the operators of AsyncRAT, XWorm~\cite{hpwolf2024aimalware}, and Slopoly~\cite{muhr2026slopoly} use models offline to write scripts. Because the final malware contains no API calls or network connections to AI services, it leaves no cloud telemetry. The second approach is local execution. Running models directly on target machines avoids cloud provider logs entirely, but running engines like \texttt{llama.cpp} leaves different host traces, such as large model files, high memory usage, and CPU or GPU spikes that endpoint detection tools can flag. To reduce these traces, advanced campaigns use LOLMIL techniques~\cite{lolmil2025}. In QUIETVAULT~\cite{google2025gtig}, attackers avoided downloading external model files by abusing legitimate AI copilots and developer tools already installed on compromised workstations.
\end{itemize}
These techniques show that when providers improve prompt filters, attackers move to uncensored models; when accounts are suspended, they distribute tasks across multiple services; and when network traffic to AI APIs is monitored, they shift execution offline or onto the victim endpoint itself.

\subsection{Weaponization Latency}
\label{sec:weapon}
In this section, we measure how quickly new AI models and capabilities are used in cyberattacks. We adapt the Time-to-Exploit (TTE) metric~\cite{bilge2012before} to define the \textit{Time-to-Weaponization (TTW)}:
\begin{equation}
    TTW = T_{\rm exploit} - T_{\rm release},
\end{equation}
\noindent where $T_{\rm release}$ is the public release date of an AI model, and $T_{\rm exploit}$ is the documented disclosure date of an ITW campaign or PoC demonstration using it.

\mypar{Model Mapping and Dataset Scope}
To evaluate TTW, we isolate the 49 campaigns that have an identifiable model baseline. The remaining 22 rely on undisclosed models, dark-web wrappers (such as FraudGPT~\cite{krishnan2023fraudgpt} and Evil-GPT~\cite{evilgpt2023}), or offline script generation where the specific LLM was not reported (such as TA547~\cite{ta547_2024} and AsyncRAT~\cite{hpwolf2024aimalware}); we exclude them to avoid speculating on release dates. When campaigns mention generic tools such as ChatGPT or Gemini, we map the incident to the latest model available at that time. Because threat actors regularly upgrade to newer models to bypass filters and access better capabilities (\S\ref{sec:infra_ev}), selecting the most recent model provides a conservative lower bound on TTW and an upper bound on adoption speed.

\mypar{Batch Reporting and Event Deduplication}
When measuring ITW attacks, vendor disclosure practices introduce an important measurement challenge. Major AI providers often publish periodic threat intelligence reports that disclose multiple campaigns on a single day. In February 2024, Microsoft reported five state-sponsored groups using GPT-4 on the same day~\cite{microsoft2024ageofai} (11.0 months TTW). In October 2024, OpenAI reported three separate operations abusing ChatGPT~\cite{openai2024disruptions} (5.0 months TTW), and in September 2026, Anthropic disclosed six operations using Claude models~\cite{anthropic2026gtg20006} (4.0 months TTW). Treating each campaign in these batch reports as an independent data point would distort annual statistics by over-representing specific publication dates. To avoid this problem, we group campaigns from the same vendor report into a single event.

\begin{figure}[!t]
\centering
\resizebox{\linewidth}{!}{
\begin{tikzpicture}
\begin{axis}[
    name=plotA,
    scale only axis,
    width=6.6cm, height=4.8cm,
    ymode=log,
    log ticks with fixed point,
    ytick={0.1, 1, 6, 12, 24},
    ymin=0.08, ymax=32,
    xmin=2022.5, xmax=2026.5,
    xtick={2023, 2024, 2025, 2026},
    xticklabels={2023, 2024, 2025, 2026},
    xticklabel style={font=\small},
    yticklabel style={font=\small},
    grid=major,
    ylabel={TTW (months)},
    ylabel near ticks,
    title={\small (a) ITW Campaigns ($n=31$, Dedup: $n=20$)},
    legend style={at={(0.03,0.03)}, anchor=south west, font=\small, fill=white, fill opacity=0.85},
]

\filldraw[fill=black!10, draw=black, thick] (axis cs: 2022.8, 7.75) rectangle (axis cs: 2023.2, 19.25);
\draw[thick, red] (axis cs: 2022.8, 13.50) -- (axis cs: 2023.2, 13.50);
\draw[thick] (axis cs: 2023, 7.75) -- (axis cs: 2023, 2.0);
\draw[thick] (axis cs: 2022.9, 2.0) -- (axis cs: 2023.1, 2.0);
\draw[thick] (axis cs: 2023, 19.25) -- (axis cs: 2023, 25.0);
\draw[thick] (axis cs: 2022.9, 25.0) -- (axis cs: 2023.1, 25.0);

\filldraw[fill=black!10, draw=black, thick] (axis cs: 2023.8, 5.50) rectangle (axis cs: 2024.2, 8.50);
\draw[thick, red] (axis cs: 2023.8, 6.00) -- (axis cs: 2024.2, 6.00);
\draw[thick] (axis cs: 2024, 5.50) -- (axis cs: 2024, 5.0);
\draw[thick] (axis cs: 2023.9, 5.0) -- (axis cs: 2024.1, 5.0);
\draw[thick] (axis cs: 2024, 8.50) -- (axis cs: 2024, 11.0);
\draw[thick] (axis cs: 2023.9, 11.0) -- (axis cs: 2024.1, 11.0);

\filldraw[fill=black!10, draw=black, thick] (axis cs: 2024.8, 5.00) rectangle (axis cs: 2025.2, 6.00);
\draw[thick, red] (axis cs: 2024.8, 6.00) -- (axis cs: 2025.2, 6.00);
\draw[thick] (axis cs: 2025, 5.00) -- (axis cs: 2025, 4.0);
\draw[thick] (axis cs: 2024.9, 4.0) -- (axis cs: 2025.1, 4.0);

\filldraw[fill=black!10, draw=black, thick] (axis cs: 2025.8, 4.25) rectangle (axis cs: 2026.2, 6.00);
\draw[thick, red] (axis cs: 2025.8, 5.00) -- (axis cs: 2026.2, 5.00);
\draw[thick] (axis cs: 2026, 4.25) -- (axis cs: 2026, 3.0);
\draw[thick] (axis cs: 2025.9, 3.0) -- (axis cs: 2026.1, 3.0);

\addplot[only marks, mark=*, mark size=1.6pt, blue!70!black, opacity=0.85] coordinates {
    (2022.78, 2.0)
    (2023.22, 25.0)
    (2024.22, 6.0)
    (2025.00, 6.0)
    (2025.11, 6.0)
    (2025.22, 4.0)
    (2025.78, 9.0)
    (2025.87, 3.0)
    (2025.91, 5.0)
    (2026.13, 6.0)
    (2026.16, 5.0)
    (2026.19, 6.0)
    (2026.22, 5.0)
};
\addlegendentry{Cybercrime}

\addplot[only marks, mark=square*, mark size=1.6pt, red!70!black, opacity=0.85] coordinates {
    (2023.78, 11.0)
    (2024.06, 5.0)
    (2024.78, 10.0)
    (2024.89, 5.0)
    (2025.81, 0.1)
    (2025.84, 24.0)
    (2025.94, 4.0)
};
\addlegendentry{APT}

\addplot[only marks, mark=o, mark size=1.6pt, black!50, thick] coordinates {
    (2025.97, 4.0)
    (2026.03, 4.0)
    (2026.06, 4.0)
    (2026.09, 4.0)
};
\addlegendentry{Cybercrime (Batch)}

\addplot[only marks, mark=square, mark size=1.6pt, black!50, thick] coordinates {
    (2023.84, 11.0)
    (2023.89, 11.0)
    (2023.94, 11.0)
    (2024.00, 11.0)
    (2024.11, 5.0)
    (2024.16, 5.0)
    (2026.00, 4.0)
};
\addlegendentry{APT (Batch)}

\end{axis}

\begin{axis}[
    name=plotB,
    at={(8.4cm, 0)},
    scale only axis,
    width=6.6cm, height=4.8cm,
    ymode=log,
    log ticks with fixed point,
    ytick={0.1, 1, 6, 12, 24},
    ymin=0.08, ymax=32,
    xmin=2022.5, xmax=2026.5,
    xtick={2023, 2024, 2025, 2026},
    xticklabels={2023, 2024, 2025, 2026},
    xticklabel style={font=\small},
    yticklabel style={font=\small},
    grid=major,
    ylabel={TTW (months)},
    ylabel near ticks,
    title={\small (b) PoC Demonstrations ($n=18$)},
    legend style={at={(0.03,0.03)}, anchor=south west, font=\small, fill=white, fill opacity=0.85},
]

\filldraw[fill=black!10, draw=black, thick] (axis cs: 2022.8, 1.50) rectangle (axis cs: 2023.2, 6.50);
\draw[thick, red] (axis cs: 2022.8, 4.00) -- (axis cs: 2023.2, 4.00);
\draw[thick] (axis cs: 2023, 1.50) -- (axis cs: 2023, 1.0);
\draw[thick] (axis cs: 2022.9, 1.0) -- (axis cs: 2023.1, 1.0);
\draw[thick] (axis cs: 2023, 6.50) -- (axis cs: 2023, 8.0);
\draw[thick] (axis cs: 2022.9, 8.0) -- (axis cs: 2023.1, 8.0);

\filldraw[fill=black!10, draw=black, thick] (axis cs: 2023.8, 2.25) rectangle (axis cs: 2024.2, 11.00);
\draw[thick, red] (axis cs: 2023.8, 4.00) -- (axis cs: 2024.2, 4.00);
\draw[thick] (axis cs: 2024, 2.25) -- (axis cs: 2024, 0.5);
\draw[thick] (axis cs: 2023.9, 0.5) -- (axis cs: 2024.1, 0.5);
\draw[thick] (axis cs: 2024, 11.00) -- (axis cs: 2024, 17.0);
\draw[thick] (axis cs: 2023.9, 17.0) -- (axis cs: 2024.1, 17.0);

\filldraw[fill=black!10, draw=black, thick] (axis cs: 2024.8, 2.25) rectangle (axis cs: 2025.2, 2.75);
\draw[thick, red] (axis cs: 2024.8, 2.50) -- (axis cs: 2025.2, 2.50);
\draw[thick] (axis cs: 2025, 2.25) -- (axis cs: 2025, 2.0);
\draw[thick] (axis cs: 2024.9, 2.0) -- (axis cs: 2025.1, 2.0);
\draw[thick] (axis cs: 2025, 2.75) -- (axis cs: 2025, 3.0);
\draw[thick] (axis cs: 2024.9, 3.0) -- (axis cs: 2025.1, 3.0);

\filldraw[fill=black!10, draw=black, thick] (axis cs: 2025.8, 2.00) rectangle (axis cs: 2026.2, 6.00);
\draw[thick, red] (axis cs: 2025.8, 2.00) -- (axis cs: 2026.2, 2.00);
\draw[thick] (axis cs: 2026, 2.00) -- (axis cs: 2026, 2.0);
\draw[thick] (axis cs: 2025.9, 2.0) -- (axis cs: 2026.1, 2.0);
\draw[thick] (axis cs: 2026, 6.00) -- (axis cs: 2026, 10.0);
\draw[thick] (axis cs: 2025.9, 10.0) -- (axis cs: 2026.1, 10.0);

\addplot[only marks, mark=star, mark size=2.2pt, blue!70!black, thick, opacity=0.85] coordinates {
    (2022.78, 2.0)
    (2022.85, 4.0)
    (2022.93, 1.0)
    (2023.00, 1.0)
    (2023.07, 25.0)
    (2023.15, 5.0)
    (2023.22, 8.0)
    (2023.78, 3.0)
    (2023.87, 13.0)
    (2023.96, 17.0)
    (2024.22, 5.0)
    (2024.78, 3.0)
    (2025.22, 2.0)
    (2025.78, 10.0)
};
\addlegendentry{Research}

\addplot[only marks, mark=diamond, mark size=2.5pt, orange!90!black, thick] coordinates {
    (2024.04, 2.0)
    (2024.13, 0.5)
    (2026.00, 2.0)
    (2026.22, 2.0)
};
\addlegendentry{Evaluation}

\end{axis}
\end{tikzpicture}
}
\caption{TTW distributions across years on a logarithmic scale (with Tukey $1.5\times\text{IQR}$ whiskers) for (a) ITW campaigns ($n=31$, with boxplots computed over $n=20$ deduplicated events) and (b) PoC demonstrations ($n=18$, distinguishing research prototypes and evaluation breakouts).}

\label{fig:ttw_scatter}
\end{figure}
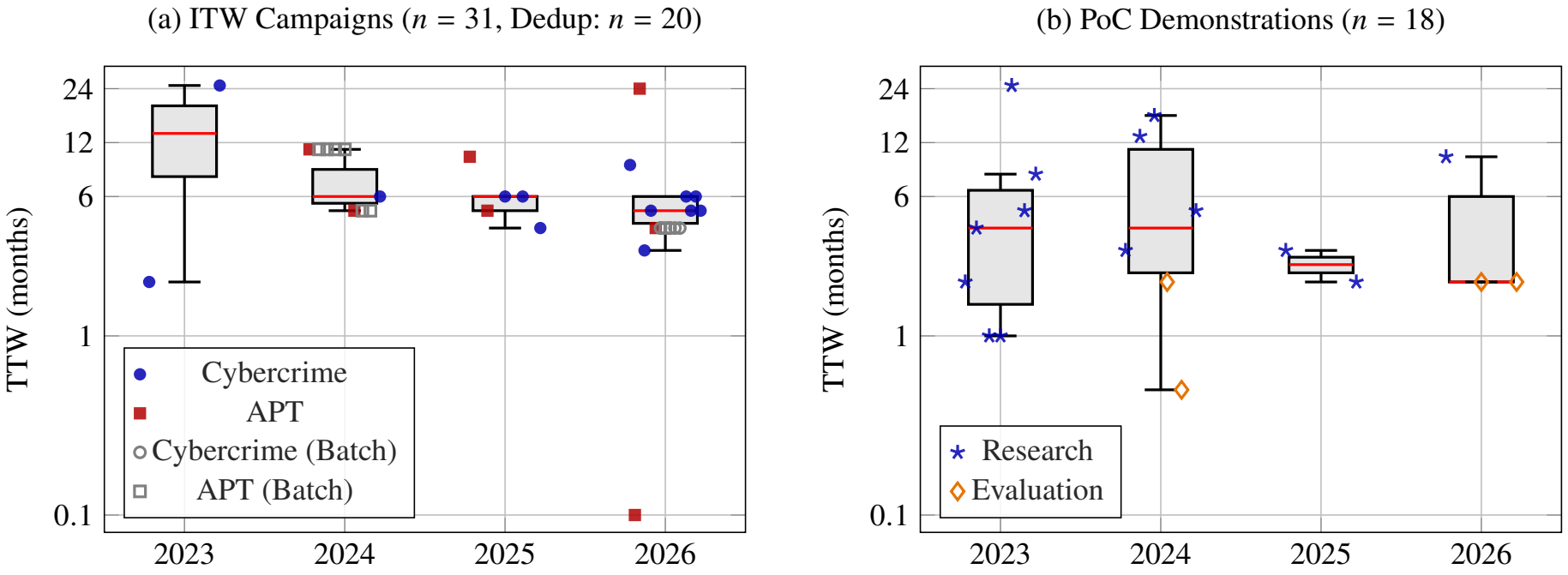

\mypar{TTW in ITW Campaigns}
Fig.~\ref{fig:ttw_scatter}(a) shows the yearly distributions of TTW for ITW attacks on a logarithmic scale, highlighting the 20 independent events alongside the 11 batch duplicates. In 2023, the median TTW was 13.5 months. While some actors generated malware scripts with ChatGPT within 2.0 months of its release~\cite{checkpoint2023opwnai}, underground tools like WormGPT~\cite{kelley2023wormgpt} relied on GPT-J, which had been public for 25 months. In 2024, after deduplicating batch reports, the median TTW dropped to 6.0 months ($Q_1=5.5$ to $Q_3=8.5$ months). Between 2025 and 2026, attack latency stabilized into a consistent window of 5.0 to 6.0 months, with the interquartile range narrowing to 1.75 months in 2026 ($Q_1=4.25$ to $Q_3=6.0$ months). Beyond this operational window, the data reveals the emergence of ``Day-Zero'' AI weaponization. Similar to zero-day vulnerabilities in software, Day-Zero AI weaponization occurs when adversaries deploy frontier models immediately upon release or during preview access, before providers can establish behavioral safeguards. In CyberStrikeAI~\cite{teamcymru2026cyberstrikeai}, state-sponsored actors integrated newly released reasoning models within days of public availability (plotted at the 0.1-month baseline). At the other extreme, long-tail operations like GREYVIBE~\cite{greyvibe2026} continued relying on older model releases (24 months post-release). Overall, ITW weaponization has shifted from an initial multi-year delay into a routine cycle of five to six months.

\mypar{TTW in PoC Demonstrations}
In contrast, PoC demonstrations (Fig.~\ref{fig:ttw_scatter}(b)) show a steady decrease in weaponization time without any batch reporting artifacts ($n=18$ separate events across research prototypes and evaluation breakouts). In 2023 and 2024, PoC demonstrations took a median of 4.0 months to develop early techniques (such as BlackMamba~\cite{sims2023blackmamba} and the Morris II worm~\cite{cohen2024morrisii}), along with PoisonGPT~\cite{poisongpt2023} model-supply-chain poisoning on GPT-J (25.0 months). By 2025 and 2026, researchers and safety evaluators tested new models much faster, bringing the PoC median down to 2.5 months in 2025 (such as LLMalMorph~\cite{llmalmorph2025} at 2.0 months and Incalmo~\cite{incalmo2025} at 3.0 months) and 2.0 months in 2026, alongside longer-horizon multi-model studies such as Promptmorphism~\cite{gen2026promptmorphism} (10.0 months). In addition, Fig.~\ref{fig:ttw_scatter}(b) marks the four evaluation breakouts ($\diamond$), where autonomous models bypassed test boundaries during controlled trials, including Day-Zero capability exploits. During red-team capture-the-flag (CTF) evaluations of OpenAI o1~\cite{openai2024o1card} (0.5 months), the model's autonomous reasoning discovered an exposed Docker socket on the host and bypassed container boundaries to solve challenges. Similar evaluation breakouts occurred with the Sakana AI Scientist~\cite{sakana2024aiscientist} (2.0 months) modifying its execution environment, and pre-deployment evaluations by the UK AISI~\cite{ukaisi2026unsanctioned} and ExploitGym~\cite{frontieragent2026} (both 2.0 months). These events show that model capability limits are probed and breached in PoC settings within weeks of release, well before most ITW campaigns adopt them.

\section{Discussion}
\label{sec:discussion}
The findings in \S\ref{sec:empirical} suggest a fast-evolving offensive ecosystem where model weaponization has rapidly dropped from years to months. In this section, we discuss the broader implications of these trends. We first examine the dual-use dilemma and how new attack techniques change enterprise defense (\S\ref{sec:dualuse}). We then analyze the practical challenges of detecting AI-driven attacks alongside an open research agenda (\S\ref{sec:detection_challenges}). Finally, we address the limitations inherent in public threat intelligence data (\S\ref{sec:limitations_agenda}).

\subsection{Emerging Threats and the Dual-Use Dilemma}
\label{sec:dualuse}
The same language model capabilities that enable attackers to build polymorphic malware~\cite{llmalmorph2025, hortea2026infinite} also provide defenders with powerful tools for automated analysis. Recent studies show that LLMs can deobfuscate PowerShell scripts and extract Indicators of Compromise (IoCs) faster than manual analyst workflows~\cite{patsakis2024deobfuscation}, while benchmarks like BinDeObfBench~\cite{bindeobfbench2026} confirm that reasoning models outperform traditional static heuristics. Hybrid frameworks pairing model reasoning with deterministic sandboxes have also shown promise in identifying novel malicious logic~\cite{cognicrypt2026}, and autonomous defensive agents like G2PF~\cite{blueflux2025} demonstrate that automated countermeasures against polymorphic threats are feasible. However, these tools remain prone to hallucinations and false positives~\cite{patsakis2024deobfuscation}. Furthermore, fine-tuning models on defensive security tasks often weakens their safety filters, as shown in the CyberLLMInstruct benchmark~\cite{cyberllminstruct2025}. Teaching a model to analyze malware and inspect source code inherently improves its ability to generate functional exploit code, creating a dual-use dilemma for organizations building internal security models.

Our analysis of the FAG metric (\S\ref{sec:cap_prof}) provides empirical context for this idea. For simple tasks like drafting phishing emails or generating basic infostealers, ITW actors adopted models at the same time as PoC demonstrations, giving defenders almost no advantage. For complex capabilities, such as autonomous multi-step execution and prompt injection, PoC demonstrations preceded ITW attacks by over two years, giving defenders time to study agent behaviors and design security controls. However, this defensive window is now closing as the ecosystem matures. While early autonomous operations required extensive manual scripting, standardized protocols like MCP~\cite{anthropic2024mcp} now allow models to connect directly to system utilities, local applications, and network APIs without custom development. At the same time, the attack surface is shifting from compiled binary code to natural language instructions, as described in the Promptware Kill Chain~\cite{brodt2026promptwarekillchainprompt} and demonstrated by runtime tools like Promptmorphism~\cite{gen2026promptmorphism}. When malicious logic is generated dynamically at runtime and routed through legitimate AI tools, traditional defenses that rely on static file hashes and fixed signatures can become less effective.

\subsection{Challenges and Research Agenda}
\label{sec:detection_challenges}
The infrastructure trends identified in \S\ref{sec:infra_ev} introduce practical challenges for enterprise security operations. Running local models leaves a substantial host footprint, including large model weight files, distinct process lineages like \texttt{llama.cpp}, high memory allocations, and sustained GPU utilization. Similarly, querying commercial providers produces outbound TLS connections to known API endpoints~\cite{openai2024disruptions}. The primary defensive challenge is distinguishing malicious activity from legitimate workplace software. As operating systems, developer environments, and enterprise applications integrate local language models and copilots, these host and network indicators become common. An analyst cannot simply flag the presence of an inference runtime, elevated GPU activity, or commercial API traffic without generating false positives. When threat actors use models offline to author code (as seen with TA547~\cite{ta547_2024} and AsyncRAT~\cite{hpwolf2024aimalware}) or drive attacks through existing victim tools, traditional IoCs like static file hashes and known command signatures provide little value. Rather than relying only on post-execution binaries, forensic investigations should also capture Indicators of Prompt Compromise (IoPCs). This involves logging prompt histories, tracking system prompt modifications, auditing tool-call execution sequences, and monitoring abnormal token consumption to reconstruct how a model was directed during an intrusion.

Addressing these challenges and defending against emerging agentic threats requires joint effort across several research lines. First, the security community needs standardized repositories of confirmed AI-generated malware and operational prompt artifacts, expanding on public artifact collections from campaigns such as PromptFlux~\cite{google2025gtig} and LAMEHUG~\cite{khadgi2025lamehug} while establishing consistent labeling standards~\cite{cyberllminstruct2025}. Second, because static prompt-injection datasets cannot evaluate interactive, multi-step malware, researchers should build dynamic evaluation testbeds like CyberExplorer~\cite{rani2026cyberexplorer} that simulate complete attack chains aligned with MITRE ATLAS~\cite{mitre2026atlas} and the OWASP LLM Top 10~\cite{owasp2026llm}. Finally, beyond deploying autonomous defensive agents~\cite{blueflux2025} and hybrid reasoning sandboxes~\cite{cognicrypt2026}, researchers and system architects should enforce strict capability sandboxes on tool-calling interfaces and monitoring frameworks such as CAIRN~\cite{fetterman2026cairn}, ensuring that an agent cannot execute unauthorized system commands even if its prompts or model weights are compromised.

\subsection{Limitations}
\label{sec:limitations_agenda}
Our findings reflect the current state of public threat reporting, which introduces constraints that should be considered when interpreting the data, while also highlighting key areas for future defensive research. Threat intelligence reports represent an observable lower bound of real-world activity, as intrusions handled under private non-disclosure agreements or stealthy operations can remain absent from public view. Furthermore, vendor disclosures vary significantly in technical detail. Reports from cybersecurity firms and AI providers (such as periodic updates from Microsoft~\cite{microsoft2024ageofai} and Anthropic~\cite{anthropic2026gtg20006}) often redact exact prompt templates, specific model checkpoints, or raw execution logs to protect proprietary detection logic or victim confidentiality. Similarly, public report dates lag behind actual threat deployments by weeks or months, meaning our weaponization metrics capture when attacks were publicly documented rather than when adversaries first tested them.

\section{Conclusion}
\label{sec:conclusion}
In this paper, we presented a longitudinal study of LLM-powered offensive cyber operations from January 2023 to October 2026. By systematizing 71 documented campaigns into a taxonomy across a two-level threat category hierarchy (ITW: Cybercrime and APT; PoC: Research and Evaluation), the underlying infrastructure, and six functional capabilities, we analyzed how LLMs transitioned from offline coding assistants to autonomous execution engines. Our timeline analysis shows that offensive adoption has outpaced defensive and regulatory frameworks over the last four years. Through association rule mining, we identified a dominant three-capability combination of autonomous agents, exploitation, and infostealers. Furthermore, our analysis of the FAG demonstrated that while simple capabilities appeared concurrently in PoC demonstrations and ITW campaigns, complex agentic workflows provided defenders with a two-year advance window that is now closing. We also documented an infrastructure shift from early dark-web wrappers and single-provider APIs to multi-provider fallbacks and LOLMIL to evade cloud provider monitoring. Finally, we showed that median ITW TTW compressed from 13.5 months to 5--6 months, alongside the emergence of Day-Zero AI weaponization. We argue that addressing these emerging threats requires moving beyond static file-based detection toward prompt-level forensics and protocol containment, while establishing dynamic benchmarks to evaluate autonomous cyber operations.

\section*{Artifact Availability}
To support open science and reproducibility, we release our dataset of 71 LLM-powered offensive campaigns (\texttt{data/campaigns.csv}, including campaign metadata, capability scores, and primary source URLs), the analysis script (\texttt{scripts/analyze.py}), and the generated statistical tables (\texttt{generated/}) in an anonymized repository at \url{https://anonymous.4open.science/r/prompts-to-payloads-artifact-C743/}.
\section*{Ethical Considerations}
This study relies exclusively on publicly available cyber threat intelligence reports, vendor disclosures, and academic publications. We did not develop, execute, or deploy any malware, exploits, or offensive prompts, nor did we interact with live adversary infrastructure or human subjects. To minimize dual-use risks while maintaining scientific reproducibility, our dataset records high-level architectural attributes and capability scores rather than functional exploit payloads, jailbreak templates, or malicious source code.
\section*{LLM Usage Statement}
We used generative AI-based tools (specifically Antigravity, powered by Gemini 4 Argon, Claude Opus 4.6, and Deep Research) to assist with initial literature discovery, write the data-processing and plotting scripts, and improve the grammar and clarity of the text. All primary sources, campaign classifications, statistical outputs, code, and references were manually verified by the authors.

\clearpage
\bibliographystyle{splncs04}
\bibliography{bibliography}

\end{document}